\documentclass[10pt,a4paper]{article}

\usepackage[T1]{fontenc}
\usepackage[utf8]{inputenc}
\usepackage{newtxtext,newtxmath}

\usepackage[
  a4paper,
  top=1.45cm,
  bottom=1.80cm,
  left=1.55cm,
  right=1.55cm,
  headheight=13pt
]{geometry}

\usepackage{amsmath,amssymb,bm}
\usepackage{graphicx}
\usepackage{booktabs}
\usepackage{array}
\usepackage{ragged2e}
\usepackage{microtype}
\usepackage{xcolor}
\usepackage{enumitem}
\usepackage{titlesec}
\usepackage{fancyhdr}
\usepackage{etoolbox}
\usepackage{caption}
\usepackage[authoryear,round]{natbib}
\usepackage{hyperref}
\usepackage{subcaption}

\usepackage{placeins}
\usepackage{amsthm}

\usepackage{algorithm}
\usepackage{algpseudocode}

\floatname{algorithm}{Protocol}
\DeclareCaptionLabelFormat{nonumber}{#1}
\theoremstyle{definition}

\newtheorem{theorem}{Theorem}
\newtheorem{proposition}{Proposition}
\newtheorem{lemma}{Lemma}
\newtheorem{corollary}{Corollary}

\theoremstyle{remark}

\definecolor{trcblue}{RGB}{0,126,159}

\hypersetup{
  colorlinks=true,
  citecolor=trcblue,
  linkcolor=trcblue,
  urlcolor=trcblue
}

\setlist[enumerate]{
  leftmargin=2.05em,
  label=\arabic*.,
  itemsep=0.35em,
  topsep=0.45em,
  parsep=0pt
}

\titleformat{\section}
  {\normalfont\bfseries\fontsize{11.2}{13}\selectfont}
  {\thesection.}
  {0.55em}
  {}

\titlespacing*{\section}
  {0pt}
  {1.35em}
  {0.72em}

\titleformat{\subsection}
  {\normalfont\bfseries\itshape\fontsize{10.2}{12}\selectfont}
  {\thesubsection.}
  {0.55em}
  {}

\titlespacing*{\subsection}
  {0pt}
  {1.05em}
  {0.45em}

\fancypagestyle{firstpage}{
  \fancyhf{}

}

\newcommand{\papertitle}{%
From Macroscopic Congestion to Microscopic Lane-Change Decisions: A Pigouvian-Inspired Coordination Framework
}

\newcommand{\paperauthors}{%
Kexin Wang$^{a*}$,
Zehao Wang$^{c}$,
Gavin Huang$^{b}$,
Jiachen Li$^{c,d}$,
Ruolin Li$^{a,b}$
}

\newcommand{\affiliationA}{%
$^{a}$Sonny Astani Department of Civil and Environmental Engineering,
University of Southern California,
Los Angeles, CA 90089, USA
}

\newcommand{\affiliationB}{%
$^{b}$Thomas Lord Department of Computer Science,
University of Southern California,
Los Angeles, CA 90089, USA
}

\newcommand{\affiliationC}{%
$^{c}$H. Milton Stewart School of Industrial and Systems Engineering,
Georgia Institute of Technology,
Atlanta, GA 30332, USA
}

\newcommand{\affiliationD}{%
$^{d}$George W. Woodruff School of Mechanical Engineering,
Georgia Institute of Technology,
Atlanta, GA 30332, USA
}

\newcommand{\paperabstract}{%
Coordinating lane-change decisions for system-level traffic efficiency requires accounting for their congestion effects. This paper presents MAPLE (Macro–Micro Aligned Predictive Lane-change coordination for traffic Efficiency), a Pigouvian-inspired framework that connects macroscopic congestion objectives with microscopic lane-change decisions through sequential best responses. Each connected automated vehicle (CAV) selects the lane choice that minimizes its first-order predicted congestion impact, given the commitments of preceding CAVs. Earlier choices inform subsequent arrival-state predictions, while later choices do not alter earlier assigned costs. We establish that this decision structure permits coordination in a single forward pass with at most three candidate cost evaluations per CAV. A Taylor-remainder analysis bounds the discrepancy between marginal scores and nonlinear predicted congestion costs, yielding selection-regret guarantees and sufficient conditions under which sequentially selected lane choices improve upon their keep-lane references. Coordination uses a one-shot infrastructure exchange per CAV, while existing vehicle controllers handle execution. Across six demand regimes with 50\% CAV penetration, MAPLE reduces mean delay by 9.5--21.3\% and increases mean throughput by 7.3--17.9\% over four conventional lane-change methods under a common executor. Comparisons with coordination-oriented methods, evaluations on a reconstructed US-101 segment, and tests across different execution controllers further demonstrate its traffic-efficiency benefits and compatibility with existing vehicle-level control.
}

\newcommand{\paperkeywords}{%
Connected automated vehicles \\
Lane-change coordination \\
Mixed-autonomy traffic \\
Marginal congestion cost \\
Sequential decision-making
}

\newcommand{\TRCFrontMatter}{%

\thispagestyle{firstpage}

\vspace*{0.20em}

{\raggedright
\fontsize{18.5}{21.5}\selectfont
\papertitle
\par}

\vspace{0.75em}

{\raggedright
\fontsize{11.5}{13.5}\selectfont
\paperauthors
\par}

\vspace{0.55em}

{\raggedright
\fontsize{8.6}{10.2}\selectfont
\itshape
\affiliationA
\par
\affiliationB
\par
\affiliationC
\par
\affiliationD
\par}

\vspace{0.85em}

\rule{\textwidth}{0.55pt}

\vspace{0.62em}

\noindent
\begin{minipage}[t]{0.29\textwidth}

{\fontsize{8.4}{9.8}\selectfont
\textls[145]{ARTICLE INFO}
\par}

\vspace{0.32em}

\rule{\linewidth}{0.45pt}

\vspace{0.40em}

{\fontsize{8.3}{9.8}\selectfont
\textit{Keywords:}
\par}

\ifstrempty{\paperkeywords}
  {
    \vspace{3.10cm}
  }
  {
    \vspace{0.25em}

    {\fontsize{8.5}{10.2}\selectfont
    \setlength{\parindent}{0pt}
    \raggedright
    \noindent
    \paperkeywords
    \par}
  }

\end{minipage}
\hfill
\begin{minipage}[t]{0.66\textwidth}

{\fontsize{8.4}{9.8}\selectfont
\textls[170]{ABSTRACT}
\par}

\vspace{0.32em}

\rule{\linewidth}{0.45pt}

\vspace{0.40em}

\ifstrempty{\paperabstract}
  {
    \vspace{3.10cm}
  }
  {
    {\fontsize{8.7}{10.7}\selectfont
    \setlength{\parindent}{0pt}
    \justifying
    \noindent
    \paperabstract
    \par}
  }

\end{minipage}

\vspace{0.38em}

\rule{\textwidth}{0.55pt}

\vspace{0.35em}
}

\begin{document}

\TRCFrontMatter

\renewcommand{\thefootnote}{\fnsymbol{footnote}}

\footnotetext[1]{%
Corresponding author.
\textit{E-mail address:} kwang255@usc.edu (Kexin Wang).
}

\renewcommand{\thefootnote}{\arabic{footnote}}

\section{Introduction}

Highway weaving areas are a persistent source of recurrent congestion~\citep{cassidy1999some,lee2008empirical}. Beyond the demand imposed by merging traffic, discretionary mainline lane changes can trigger disturbances and reduce capacity~\citep{laval2006lane,chen2018capacity}. Drivers typically evaluate such maneuvers from locally observable speeds and gaps~\citep{gipps1986model,zheng2014recent}; a change that improves one vehicle's progress can nevertheless delay the surrounding stream when many vehicles act on the same local incentive~\citep{ahn2007freeway}. Lane changes in weaving areas can therefore generate congestion
externalities: individual benefits arise at the vehicle level,
while their collective effects appear in macroscopic lane
densities and speeds~\citep{pigou2017economics,vickrey1969congestion}.

Conventional traffic-control instruments do not directly act on this externality. Ramp metering regulates aggregate inflow~\citep{papageorgiou1991alinea,papageorgiou2002freeway}, while conventional tolling prices routes or facilities on a timescale far coarser than an individual lane change~\citep{yang2005mathematical,de2011traffic}. Connected automated vehicles (CAVs) and vehicle-to-infrastructure (V2I) communication make intervention at the lane-choice level possible~\citep{talebpour2016influence,stern2018dissipation}, but existing approaches retain a difficult trade-off. Centralized controllers can optimize coupled maneuvers but require detailed vehicle information and timely joint computation~\citep{rios2016survey,chen2021harnessing}. Decentralized learning reduces online coordination, yet represents the system objective only through the training reward~\citep{vinitsky2020optimizing}. Both approaches are further complicated by mixed traffic, in which human-driven vehicles (HDVs) are neither connected nor directly controllable.

The unresolved design problem is how to translate the macroscopic
consequences of individual lane changes into a decision criterion
that each CAV can use locally. Such a criterion should account
for the downstream conditions the vehicle will encounter and
the lane choices already committed by other CAVs, while remaining
compatible with existing lower-level controllers.
We ask whether CAVs can select lane choices through sequential
best responses, without V2V negotiation or joint trajectory
optimization, while maintaining a verifiable relationship
between their assigned costs and predicted system congestion.

MAPLE addresses this problem through predicted marginal
congestion pricing. For each eligible CAV, a roadside unit
(RSU) predicts the lane-level state at its arrival time,
incorporating earlier CAV commitments and expected HDV
movements. A second-order model retains density and speed
as independent states, allowing the regulator to distinguish
forming from dissipating congestion at similar densities.
The gradient of a congestion objective combining instantaneous,
transitional, and residual costs weights the density and
speed changes induced by each feasible lane choice.
The resulting marginal congestion cost guides the CAV's
best response to preceding commitments. Once acknowledged,
its choice informs subsequent predictions, while later choices
do not alter earlier assigned costs. This one-way dependence
enables coordination in a single forward pass through a
one-shot V2I exchange per CAV. HDVs receive no broadcast
and are represented by a quantal-response
model~\citep{mckelvey1995quantal}, while each vehicle's
lower-level controller remains responsible for lane-change execution.

The main contributions of this paper are as follows:
\begin{itemize}

  \item
  We develop a macro--micro framework that coordinates CAV
  lane changes through sequential best responses to predicted
  marginal congestion costs. Earlier commitments inform
  subsequent arrival-state predictions, allowing individual
  lane choices to account for prior decisions through a
  one-shot V2I exchange per CAV. The framework separates
  congestion-based lane-choice selection from lower-level
  execution.

  \item
  We establish the computational and predicted-cost properties
  of the sequential decision process. Coordination requires
  a single forward pass with at most $3N^{\mathrm{CAV}}$
  candidate cost evaluations. Taylor-remainder bounds
  quantify the selection regret relative to nonlinear
  predicted-cost minimization and provide sufficient
  conditions under which the selected lane choices reduce
  predicted congestion cost relative to their keep references.

  \item
  We evaluate MAPLE across six controlled demand regimes
  and a reconstructed US-101 weaving segment.
  Under a common executor, MAPLE reduces mean delay by
  9.5--21.3\% and increases mean throughput by 7.3--17.9\%
  over four conventional lane-change methods.
  Data-based calibration, comparisons with coordination-oriented
  methods, CAV penetration analysis, executor replacement,
  and targeted ablations further assess the framework's
  traffic benefits and the roles of its prediction and
  congestion-cost components.

\end{itemize}

Section~\ref{sec:related_work} positions MAPLE relative to
lane-change control, congestion pricing, and macroscopic
prediction. Section~\ref{sec:strategic_setting} defines the
problem setting, and Section~\ref{sec:state_transition}
presents the MAPLE framework and coordination protocol.
Section~\ref{sec:incentive_alignment} establishes predicted-cost
alignment and the properties of sequential best responses.
Section~\ref{sec:experiment} presents the empirical evaluation,
followed by conclusions in Section~\ref{sec:conclusion}.

\section{Related Work} \label{sec:related_work}

\subsection{Lane-Change Control for System Efficiency}
Microscopic lane-change models typically optimize an individual or local interaction criterion through gap acceptance, incentive comparison, or games among neighboring vehicles~\citep{gipps1986model,erdmann2015sumo,kesting2007general,talebpour2015modeling,wang2015game,zheng2014recent}. CAV research extends this scope through centralized maneuver optimization near bottlenecks~\citep{rios2016survey,chen2021harnessing}, transferable-payment negotiation~\citep{lin2019pay}, and reinforcement learning with system-oriented rewards~\citep{vinitsky2020optimizing,li2022decision,zhou2022multi,zhang2022multi}, in some cases augmented with cooperative forecasting of neighboring agents~\citep{wang2026coopuq}. These approaches can represent broader traffic effects, but respectively require timely joint computation, pairwise transactions, or a learned reward-to-policy mapping whose online decision criterion does not explicitly expose the macroscopic cost. 

Macroscopic control begins from that system objective. First-order multi-lane models optimize aggregate lateral flows, lane assignments, ramp metering, or variable speed limits~\citep{roncoli2015traffic,roncoli2017lane,zhang2016combined}, but require an additional mechanism to realize the prescribed flow through individual vehicles. Macro--micro frameworks provide this realization through moving-bottleneck speed control, platoon coordination, and integrated tactical and trajectory planning~\citep{tajdari2020feedback,piacentini2018traffic,vcivcic2018traffic,ferrara2022multi,yang2025macro}. The closest comparison is \citet{yang2025macro}, which combines macroscopic lane control with game-theoretic trajectory planning at motorway bottlenecks. MAPLE differs at the interface: it broadcasts an incentive-like lane-level signal rather than target trajectories, leaves execution to the onboard controller, and explicitly bounds the local mismatch between the lane-choice score and nonlinear predicted congestion cost.

\subsection{Marginal Cost Pricing in Transportation}
Marginal cost pricing addresses congestion externalities by charging a user for the delay imposed on others~\citep{pigou2017economics,beckmann1956studies}. Classical formulations price routes, links, or departure times to support system-efficient traffic assignments~\citep{wardrop1952road,vickrey1969congestion,yang2005mathematical,de2011traffic}; related game-theoretic results connect marginal external costs to social-welfare potentials~\citep{rosenthal1973class,monderer1996potential,sandholm2002evolutionary,marden2009cooperative}. Adaptive tolls and tradable permits move these ideas toward real-time network operation~\citep{sharon2017network,akamatsu2017tradable}.

The Pigouvian principle motivates the use of marginal cost signals to connect individual decisions with their broader congestion consequences~\citep{pigou2017economics,de2011traffic}. At the maneuver level, this perspective suggests guiding lane changes through signals that account for their effects on surrounding traffic. Existing V2V payment schemes pursue this connection through utility transfers between an ego vehicle and its prospective follower~\citep{lin2019pay}. MAPLE instead uses infrastructure to translate predicted aggregate lane-level congestion into a local lane-choice score. Its construction is Pigouvian-inspired: the score approximates the change in aggregate congestion cost without separately identifying the ego vehicle’s private cost and the cost imposed on others. Each CAV also evaluates its lane choice against its own predicted arrival state, so these agent-specific objectives do not directly define a common social-cost potential. Accordingly, our analysis establishes local alignment between marginal scores and nonlinear predicted congestion costs, together with the single-pass property of the sequential decision process.

\subsection{Macroscopic Traffic-Flow Models for Prediction}
First-order traffic models recover speed from density through a static fundamental diagram~\citep{lighthill1955kinematic,richards1956shock,daganzo1994cell} and are widely used for lane-level control and macroscopic lane-changing analysis~\citep{laval2006lane,jin2010kinematic,roncoli2015traffic,vcivcic2018traffic}. Second-order models instead retain speed as a dynamic state~\citep{messmer1990metanet,daganzo1995requiem,aw2000resurrection,zhang2002non} and support short-horizon prediction in ramp metering, variable speed limits, and model predictive control~\citep{kotsialos2002traffic,hegyi2005model}. This distinction matters at weaving areas because forming and dissipating congestion can share the same density while exhibiting different speeds. MAPLE uses a lane-level second-order model to predict the arrival states used to compute marginal congestion costs for individual lane choices.

\subsection{Prior Work}
This paper extends our earlier aggregate models of lane choice at diverges, on-ramps, and weaving bottlenecks~\citep{li2019extended,li2020game,he2025stay}. Subsequent work used altruistic vehicles or infrastructure pricing to improve equilibrium traffic assignments~\citep{li2021employing,li2021highway,li2024unified}, including a Stackelberg--Wardrop model of CAV and HDV lane shares at a weaving ramp~\citep{wang2026altruism}. Those models operate on stationary aggregate flows. MAPLE moves the intervention to individual lane choices, resolved online against vehicle-specific predicted arrival states.

\section{Problem Setting}\label{sec:strategic_setting}

Let $\mathcal{N}=\mathcal{N}^{\mathrm{CAV}}\cup
\mathcal{N}^{\mathrm{HDV}}$ be the disjoint union of the CAVs
and HDVs that pass through the control region, with
cardinalities $N^{\mathrm{CAV}}$ and $N^{\mathrm{HDV}}$.
CAVs make lane choices sequentially, while HDVs follow a
fixed behavioral policy.

The microscopic state of vehicle $i\in\mathcal{N}$ is
\begin{equation}
    x_i(t)=\big(p_i(t),v_i(t)\big),
\end{equation}
where $p_i(t)=(p_i^x(t),p_i^y(t))$ and
$v_i(t)=(v_i^x(t),v_i^y(t))$ are its longitudinal and
lateral position and velocity, respectively.
Each eligible CAV selects a lane choice
$m_i\in\mathcal{M}_i\subseteq
\{\mathrm{keep},\mathrm{left},\mathrm{right}\}$,
where the nonempty feasible set $\mathcal{M}_i$ accounts
for lane-adjacency and route constraints.
Each eligible CAV makes at most one coordinated
discretionary lane-change decision within the control
region. Route-mandatory merges and diverges remain
part of the predicted traffic movements.

MAPLE determines the lane choice $m_i$.
Once a lane choice is committed, the vehicle's lower-level
controller handles gap acceptance and determines the
longitudinal and lateral trajectory for its execution.

Let $\mathcal{L}$ denote the sensing-region lanes.
The lane-level macro state is
\begin{equation}
    z_n(t)=\big(\rho_n(t),\bar v_n(t)\big),
    \qquad n\in\mathcal{L},
\end{equation}
where $\rho_n(t)$ and $\bar v_n(t)$ are the density and
average longitudinal speed of lane $n$ in the sensing
region.

For each vehicle $i$, let $t_i$ denote its entry time
into the control region and $T_i:=t_i+\tau_i$ its
predicted arrival time at the sensing region.
An eligible CAV selects its lane choice at $t_i$ and
evaluates its predicted congestion impact at $T_i$.
Entry times, together with a deterministic tie-breaking
rule, induce a strict total order $\prec$ on the
vehicles; its restriction to eligible CAVs is the
CAV commitment order.
We write $m_{\prec i}$ for the lane choices already
committed by predecessor CAVs when CAV $i$ acts.

CAVs and HDVs use different information for lane choice.
At its decision time, CAV $i$ receives the predicted
lane states, marginal prices, and candidate state
changes from the roadside unit (RSU):
\begin{equation}
    o_i(t_i)
    =
    \left(
        x_i(t_i),\,
        \left\{
            z_n(T_i),\,
            \lambda_n(T_i),\,
            \{\Delta z_n^i(m)\}_{m\in\mathcal{M}_i}
        \right\}_{n\in\mathcal{L}}
    \right).
\end{equation}
The predicted states incorporate predecessor
commitments $m_{\prec i}$.
The marginal price $\lambda_n(T_i)$ and candidate
state change $\Delta z_n^i(m)$ are defined in
Sections~\ref{sec:congestion_cost}
and~\ref{sec:cost_model}, respectively.

HDVs receive no roadside broadcast and act on
current conditions in their own and adjacent lanes.
Let
$\mathcal{L}_j(t)=
\{n_j(t)-1,n_j(t),n_j(t)+1\}\cap\mathcal{L}$.
The observation used by the HDV model is
\begin{equation}
    o_j(t)
    =
    \left(
        x_j(t),\,
        \{z_n(t)\}_{n\in\mathcal{L}_j(t)}
    \right),
    \qquad j\in\mathcal{N}^{\mathrm{HDV}}.
\end{equation}
Each HDV $j$ follows a fixed policy
$\pi_j(\cdot\mid o_j(t))$, under which its lane choice
follows a logit response to the lane-change cost
$J_j^{\mathrm{lc}}$, as specified in
Section~\ref{sec:hdv_logit}.

For CAV $i$, the marginal congestion cost
$J_i(m_i;m_{\prec i})$ is defined in
Section~\ref{sec:cost_model}.
Given the predecessor commitments, it selects
\begin{equation}
    m_i^\star
    \in
    \arg\min_{m_i\in\mathcal{M}_i}
    J_i(m_i;m_{\prec i}).
    \label{eq:best_response}
\end{equation}
This choice is a best response to the preceding
CAVs' commitments under the assigned cost.
After committing $m_i^\star$, the CAV returns
$\operatorname{ACK}_i=(i,m_i^\star)$ to the RSU,
which incorporates the commitment into subsequent
predictions, while the lower-level controller
handles lane-change execution.

\section{The MAPLE Framework} \label{sec:state_transition}

\begin{figure*}[t]
  \centering
  \includegraphics[width=0.85\textwidth]{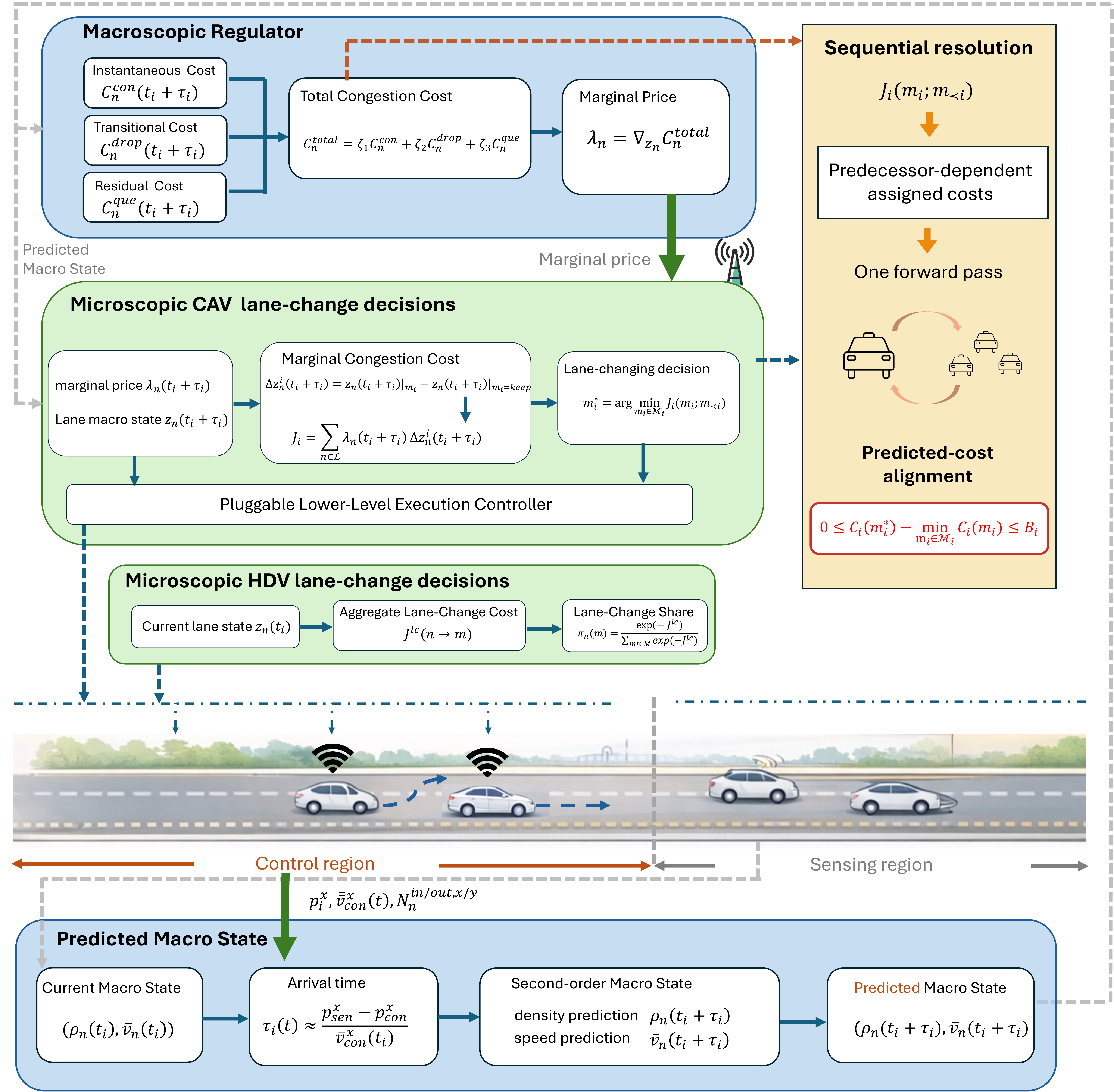}
  \caption{Overview of MAPLE framework. The macroscopic regulator predicts the lane-level macro state at each CAV's arrival time, converts it into the lane-level marginal price $\lambda_n$, and broadcasts it through a one-shot V2I exchange. Each CAV combines the price with its own marginal contribution $\Delta z_n^i$ and commits the lane choice that minimizes its marginal congestion cost $J_i$, while HDVs receive no broadcast and follow a quantal-response model. The framework acts only on the lane-change decision; execution is delegated to each vehicle's lower-level controller.}
  \label{fig:pipeline}
\end{figure*}

\subsection{Predicted Macro State}\label{sec:predict_macro_state}

For CAV $i\in\mathcal N^{\mathrm{CAV}}$, the control action is the lane choice $u_i(t)=m_i(t)\in\{\text{keep},\text{left},\text{right}\}$, which specifies whether agent $i$ remains in its current lane or moves to the adjacent left or right lane. A CAV commits its lane choice upon entering the control region at time $t_i$ and evaluates its predicted effect at the sensing-region arrival time $T_i$.
Actual execution remains subject to the lower-level
controller's checks. The decision must therefore be evaluated against the traffic state at $T_i$. We define the interval between commitment and predicted arrival as the action--state lag $\tau_i$:
\begin{equation}
  \tau_i \approx \frac{p_\text{sen}^x-p_\text{con}^x}{\bar{v}_\text{con}^x(t_i)},
  \label{eq:lag}
\end{equation}
where $p_\text{con}^x$ and $p_\text{sen}^x$ denote the upstream boundaries of the control and sensing regions, respectively, and $\bar{v}_\text{con}^x(t_i)$ is the space-mean speed across the control-region lanes when vehicle $i$ enters at time $t_i$.

Vehicle $i$ is predicted to reach the sensing region at $T_i$, and its
lane choice is evaluated against the corresponding macro state $z_n(T_i)$. A
first-order model imposes $\bar v_n=V(\rho_n)$ and therefore cannot distinguish
forming from dissipating states that share a density. We instead use a reduced
second-order METANET model~\citep{messmer1990metanet,kotsialos2002traffic,papageorgiou1990modelling},
which retains density and speed as independent states. The predictions are
\begin{equation}
  \rho_n(T_i) = \rho_n(t_i)+\frac{1}{L_n}\Big[\big(N_n^{\text{in},x}[t_i,T_i]
  -N_n^{\text{out},x}[t_i,T_i]\big)+\big(N_n^{\text{in},y}[t_i,T_i]-N_n^{\text{out},y}[t_i,T_i]\big)\Big],
  \label{eq:rho_pred}
\end{equation}
\begin{equation}
  \bar{v}_n(T_i)=\bar{v}_n(t_i)+\frac{\tau_i}{\tau_{\mathrm{rel}}}\big[V(\rho_n(T_i))-\bar{v}_n(t_i)\big]-\frac{\delta}{L_n}\,\frac{\bar{v}_n(t_i)\big(N_n^{\text{in},y}[t_i,T_i]+N_n^{\text{out},y}[t_i,T_i]\big)}{\rho_n(T_i)+\kappa},
  \label{eq:v_pred}
\end{equation}
where $V(\rho_n)=v_n^{\mathrm{free}}\exp\big[-\tfrac{1}{a}\big(\tfrac{\rho_n}{\rho_{\mathrm{cr}}}\big)^a\big]$
is the equilibrium speed under the fundamental diagram (FD), $v_n^{\mathrm{free}}$ is the
free-flow speed, $a$ is the FD shape parameter, $\rho_{\mathrm{cr}}$ is the critical density,
$\tau_{\mathrm{rel}}$ is the relaxation time, $\delta$ is the speed-drop coefficient, and
$\kappa>0$ keeps the denominator bounded away from zero as $\rho_n\to0$. These parameters are calibrated in Section~\ref{sec:exp_setting}. The four counts collect the vehicles entering and leaving lane $n$ over $[t_i,t_i+\tau_i]$, separated by direction: $N_n^{\text{in},x}$ and $N_n^{\text{out},x}$ count vehicles crossing the upstream and downstream boundaries longitudinally, whereas $N_n^{\text{in},y}$ and $N_n^{\text{out},y}$ count lateral movements, including committed discretionary lane changes and route-mandatory ramp merges and diverges:
\begin{align}
  N_n^{\text{in},x} &= \big|\{k \in \mathcal{N} : t_i<T_k<T_i,\ n_k(t_i) = n\}\big|+\mathbf{1}[n=n_i(t_i)], \quad 
  N_n^{\text{out},x} = \sum_{k:\ p_k^x(t_i) \geq p_\text{sen}^x,\ n_k(t_i) = n} \mathbf{1}\big[p_k^x(t_i)+\bar{v}_n(t_i)\,\tau_i \geq p_\text{exit}^x\big], \notag \\[2pt]
  N_n^{\text{in},y} &= \underbrace{\sum_{\substack{i' \in \mathcal{N}^\text{CAV}:\ i'\prec i,\; 
  t_i<T_{i'}<T_i \\ n_{i'}(t_i) \neq n}} \mathbf{1}\big[\operatorname{tgt}(m_{i'}) = n\big]}_{\text{CAV lane-change}}
  \;+\; \underbrace{\sum_{\substack{j \in \mathcal{N}^\text{HDV}:\ j\prec i,\;
  t_i<T_j<T_i \\ n_j(t_i) \neq n}} \pi_{n_j}(n)}_{\text{HDV lane-change}}
  \;+\; \underbrace{R_n^\text{on}}_{\text{mandatory merges}}, \notag \\[10pt]
  N_n^{\text{out},y} &= \underbrace{\sum_{\substack{i' \in \mathcal{N}^\text{CAV}:\ i'\prec i,\; t_i<T_{i'}<T_i \\ n_{i'}(t_i) = n}} \mathbf{1}\big[\operatorname{tgt}(m_{i'}) \neq n\big]}_{\text{CAV lane-change}}
  \;+\; \underbrace{\sum_{\substack{j \in \mathcal{N}^\text{HDV}:\ j\prec i,\; t_i<T_j<T_i \\ n_j(t_i) = n}} \big(1-\pi_{n_j}(n)\big)}_{\text{HDV lane-change}}
  \;+\; \underbrace{R_n^\text{off}}_{\text{mandatory diverges}}, \notag
\end{align}
where $n_k(t_i)$ is the lane occupied by vehicle $k$ at time $t_i$, $\operatorname{tgt}(m_{i'})\in\mathcal{L}$ is the lane occupied by CAV $i'$ after executing $m_{i'}$, $p_\text{exit}^x=p_\text{sen}^x+L_n$ is the downstream end of the sensing region, and $R_n^\text{on}$ and $R_n^\text{off}$ are the mandatory ramp merges into and diverges from lane $n$ within $[t_i,t_i+\tau_i]$. Each predecessor CAV's commitment is available to the roadside regulator through Equation~\eqref{eq:best_response}; HDV movements enter through the expected lane-choice shares defined in Section~\ref{sec:hdv_logit}. The keep-reference state at $T_i$ is evaluated just after ego's predicted entry into the sensing region. Accordingly, $N_n^{\text{in},x}$ adds ego in its current lane at the endpoint $T_i$, while the strict inequalities count the other arrivals before that endpoint. The reference includes predecessor and HDV contributions but excludes ego's candidate lateral movement.

\subsection{Congestion Cost for Lane-Change Decision}\label{sec:congestion_cost}
The lane-level cost combines congestion at $T_i$, its evolution over $[t_i,T_i]$, and the queueing burden that remains after $T_i$. These intervals motivate three complementary components. The instantaneous term measures the free-flow delay implied by the predicted state, accumulated over the lag $\tau_i$~\citep{chen2001freeway}:
\begin{align}
  C_n^{\mathrm{con}}(t_i+\tau_i)=\tau_i q_n(t_i+\tau_i) L_n\Big(\frac{1}{\bar{v}_n(t_i+\tau_i)}-\frac{1}{v_n^{\mathrm{free}}}\Big), \label{eq:con_cost}
\end{align}
where $q_n=\rho_n\bar v_n$ is flow, $L_n$ is the sensing-region length, and $v_n^{\mathrm{free}}$ is free-flow speed. Because the expression retains $\bar v_n$, it assigns a higher cost to the congested branch than to the free-flow branch at the same flow.

The instantaneous term cannot distinguish a deteriorating lane from a recovering lane at the same predicted state. The transitional term therefore measures the speed decline over $[t_i,T_i]$:
\begin{align}
  C_n^{\mathrm{drop}}(t_i+\tau_i)= \tau_i L_n \rho_n(t_i+\tau_i)\, \eta \log\Big[1+\exp\Big(\frac{\bar{v}_n(t_i)-\bar{v}_n(t_i+\tau_i)}{\eta v_n^{\mathrm{free}}}\Big)\Big], \label{eq:drop_cost}
\end{align}
where $\eta>0$ sets the relevant speed-change scale. The softplus form approaches the full deterioration rate for a large predicted drop, discounts small changes smoothly, and assigns little cost to recovery.

\begin{figure}[t]
    \centering
    \begin{minipage}[b]{0.45\textwidth}
        \centering
        \includegraphics[width=\linewidth]{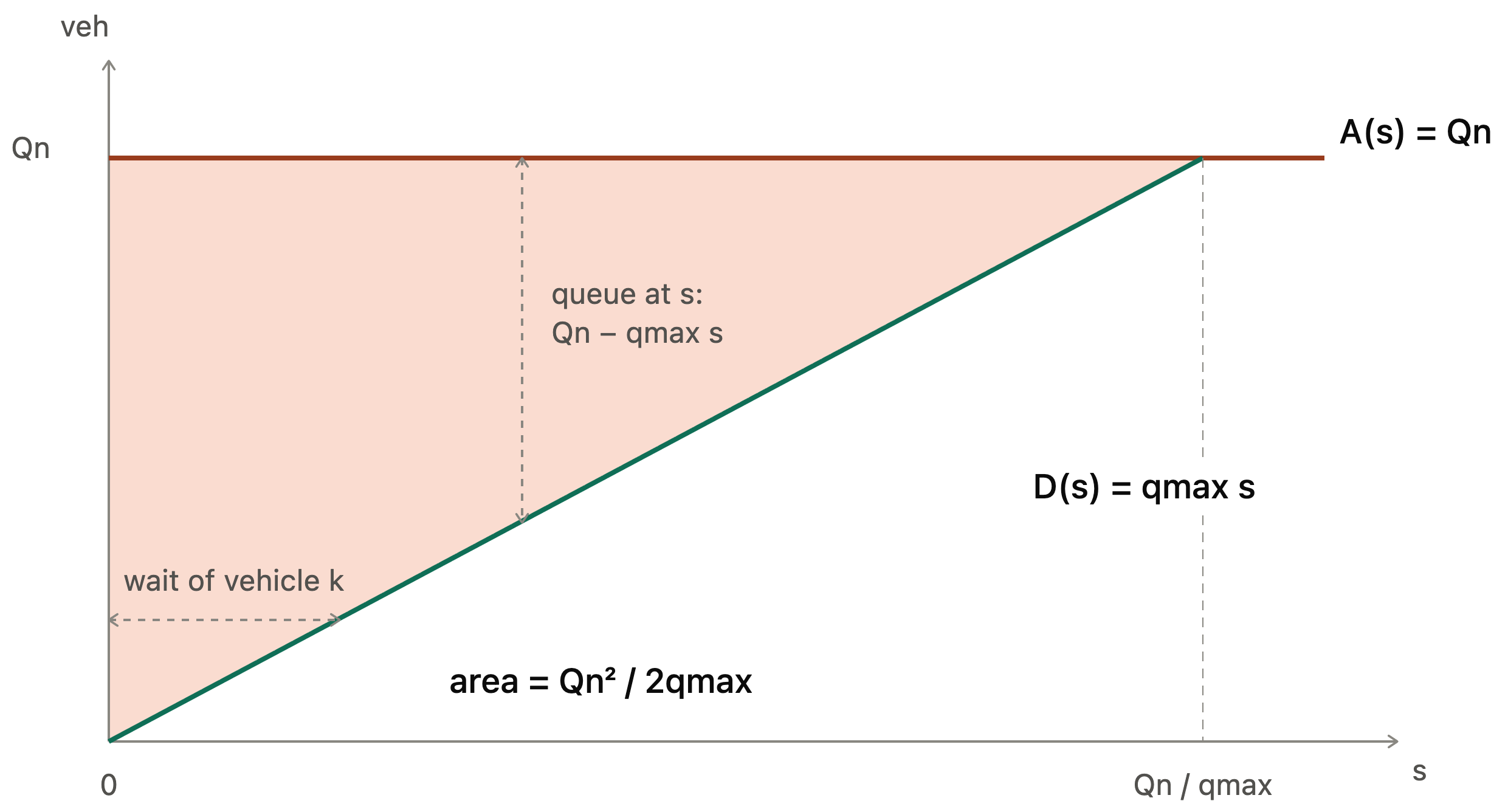}
        \captionof{figure}{Cumulative-curve construction of the residual congestion cost $C_n^{\mathrm{que}}$. Vehicles above the critical density arrive as $Q_n$ and discharge at capacity $q_n^{\max}$, so the delay still required to clear the queue is the triangular area between the two curves.}
        \label{fig:que_cost}
    \end{minipage}
    \hspace{0.5em}
    \begin{minipage}[b]{0.45\textwidth}
        \centering
        \includegraphics[width=\linewidth]{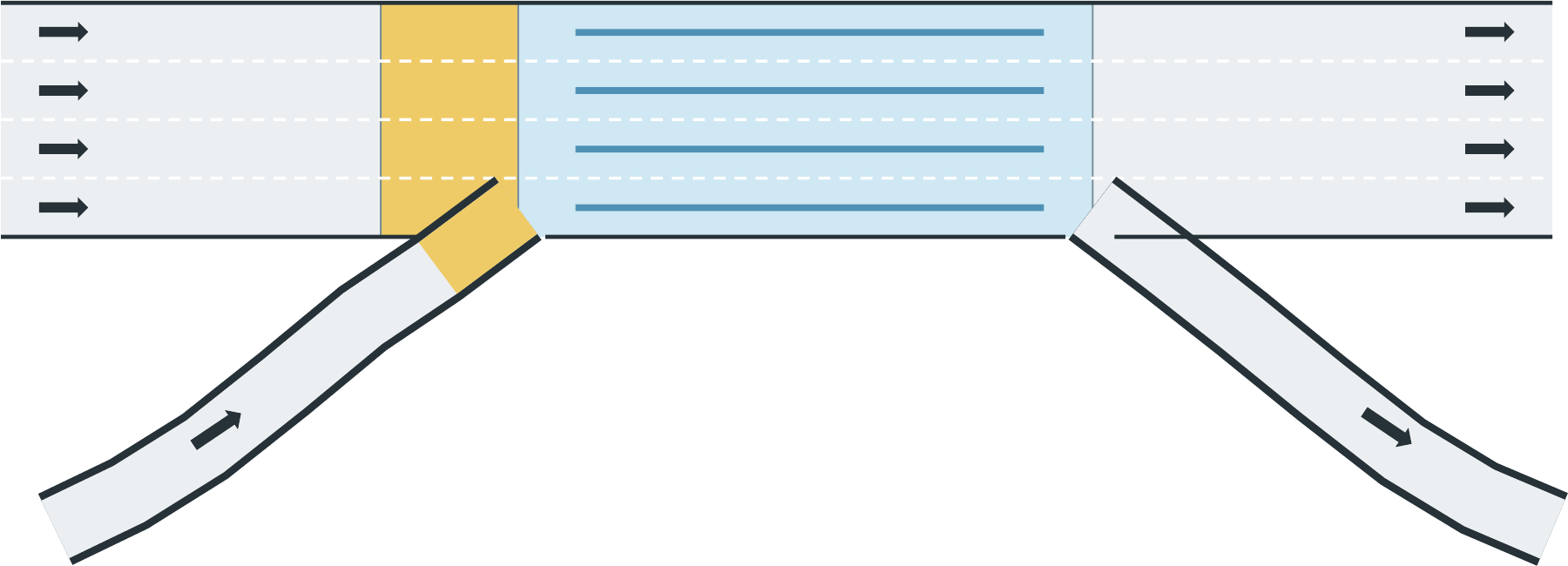}
        \captionof{figure}{Geometry of the controlled synthetic weaving scenario (SYN): four mainline lanes with an on-ramp merge at $x=450$~m and an off-ramp diverge at $x=950$~m. The yellow area is the control region, and the blue area is the sensing region.}
        \label{fig:syn}
    \end{minipage}
\end{figure}

Neither term accounts for delay already committed beyond $T_i$. Moreover, as $\bar v_n\to0$, the density gradient of $C_n^{\mathrm{con}}$ plateaus. The residual term instead prices the time required to discharge the excess occupancy after the lane choice takes effect:
\begin{equation}
  C_n^{\mathrm{que}}(t_i+\tau_i)
  \;=\; \int_{0}^{Q_n/q_n^{\max}}\!\bigl(Q_n-q_n^{\max}s\bigr)\,\mathrm{d}s
  \;=\; \frac{Q_n^2(t_i+\tau_i)}{2\,q_n^{\max}}\,,
  \label{eq:que_cost}
\end{equation}
with $Q_n(t_i+\tau_i):=L_n\bigl[\rho_n(t_i+\tau_i)-\rho_{\mathrm{cr}}\bigr]_+$ and $q_n^{\max}=\rho_{\mathrm{cr}}V(\rho_{\mathrm{cr}})$. Equation~\eqref{eq:que_cost} gives the vehicle-time required to discharge, at capacity, the vehicles in excess of the critical-density occupancy. Following the cumulative-curve analysis of deterministic queueing~\citep{daganzo1997fundamentals,
newell2013applications}, this delay equals the triangular area between the cumulative arrival and departure curves, illustrated in Figure~\ref{fig:que_cost}.

The regulator combines the three components into the lane-level total congestion cost:
\begin{align}
  C_n^{\mathrm{total}}(t_i+\tau_i) = \zeta_1 C_n^{\mathrm{con}}(t_i+\tau_i)
  + \zeta_2 C_n^{\mathrm{drop}}(t_i+\tau_i)
  + \zeta_3 C_n^{\mathrm{que}}(t_i+\tau_i),
  \label{eq:total_cost}
\end{align}
where $\zeta_1,\zeta_2,\zeta_3\ge0$. All terms have units of vehicle-seconds and provide complementary proxies for congestion burden. Section~\ref{sec:frame_calibration} calibrates these
weights against observed cumulative lane delay.


The lane-level marginal price $\lambda_n=(\lambda_n^\rho,\lambda_n^{\bar v})$ is the gradient of $C_n^{\mathrm{total}}$ with respect to the lane-level macro state:
\begin{equation}
  \lambda_n(t_i+\tau_i)
  := \nabla_{z_n} C_n^{\mathrm{total}}\big(z_n(t_i+\tau_i)\big)
  = \Big(\tfrac{\partial C_n^{\mathrm{total}}}{\partial \rho_n},\
         \tfrac{\partial C_n^{\mathrm{total}}}{\partial \bar v_n}\Big)=\Big(\lambda_n^\rho, \lambda_n^{\bar{v}}\Big).
  \label{eq:price}
\end{equation}

Because $\rho_n$ and $\bar v_n$ are independent state variables in the second-order model, the two price components at $z_n(T_i)$ are
\begin{align}
  \lambda_n^\rho
  &= \zeta_1\tau_iL_n\left(1-\frac{\bar v_n(T_i)}{v_n^{\mathrm{free}}}\right)
  +\zeta_2\tau_iL_n\eta\log\!\left[1+\exp\!\left(\frac{\bar v_n(t_i)-\bar v_n(T_i)}{\eta v_n^{\mathrm{free}}}\right)\right]
  +\zeta_3\frac{L_n^2}{q_n^{\max}}[\rho_n(T_i)-\rho_{\mathrm{cr}}]_+, \\ 
  \lambda_n^{\bar v}
  &= -\zeta_1\frac{\tau_iL_n\rho_n(T_i)}{v_n^{\mathrm{free}}}
  -\zeta_2\frac{\tau_iL_n\rho_n(T_i)}{v_n^{\mathrm{free}}}
  \sigma\!\left(\frac{\bar v_n(t_i)-\bar v_n(T_i)}{\eta v_n^{\mathrm{free}}}\right),
\end{align}
where $\sigma(\cdot)$ is the logistic function, i.e., the derivative of the softplus function.

\subsection{CAV Macro-Micro Cost Model}\label{sec:cost_model}

The per-agent marginal contribution $\Delta z_n^i=(\Delta\rho_n^i,\Delta\bar v_n^i)$ is the difference between the predicted macro state under agent $i$'s candidate lane choice $m_i$ and the keep-reference state, holding the predecessor commitments $m_{\prec i}$ fixed:
\begin{equation}
  \Delta z_n^i(m_i)
  :=z_n(T_i)\big|_{m_{\prec i},m_i}
  -z_n(T_i)\big|_{m_{\prec i},\mathrm{keep}}.
  \label{eq:marginal_contribution}
\end{equation}

From Equations~\eqref{eq:rho_pred} and~\eqref{eq:v_pred}, agent $i$ affects only
the lateral counts and predicted states of its current and target lanes. In the
following expressions, unadorned lane states and counts denote the
keep-reference quantities for $T_i$. The density and speed contributions are
\begin{align}
  \Delta \rho_n^i (m_i)
  = \frac{1}{L_n}\Big( \mathbf{1}\big[n = \operatorname{tgt}(m_i)\big] 
     - \mathbf{1}\big[n = n_i(t_i)\big] \Big), 
  \qquad \forall n \in \mathcal{L}, \label{eq:delta_rho}
\end{align}
\begin{align}
  \Delta \bar{v}_n^i(m_i)
  &= \frac{\tau_i}{\tau_{\mathrm{rel}}}\big[V(\rho_n+\Delta \rho_n^i(m_i))-V(\rho_n)\big]
  -\frac{\delta}{L_n}\bar{v}_n(t_i)
  \left[
  \frac{N_n^{\text{in},y}+N_n^{\text{out},y}+\Delta N_n^i}{\rho_n+\Delta\rho_n^i+\kappa}
  -\frac{N_n^{\text{in},y}+N_n^{\text{out},y}}{\rho_n+\kappa}
  \right]. \label{eq:delta_v}
\end{align}
Here $\Delta N_n^i=L_n|\Delta\rho_n^i|$ is the additional lateral-movement count induced on lane $n$, and $\operatorname{tgt}(\mathrm{keep}):=n_i(t_i)$. The count is unsigned because Equation~\eqref{eq:v_pred} represents the speed disturbance from both lateral inflow and lateral outflow; the signed occupancy change remains in $\Delta\rho_n^i$. A lane change therefore perturbs its current and target lanes, whereas lane keeping gives $\Delta z_n^i(\mathrm{keep})=0$ for every lane.

For CAV $i$, let $\lambda_n^{i}:=\lambda_n(T_i)$ denote the price evaluated at its keep-reference state. Its marginal congestion cost is
\begin{equation}
  J_i(m_i;m_{\prec i})
  :=\sum_{n\in\mathcal{L}}(\lambda_n^{i})^\top\Delta z_n^i(m_i)
  =\sum_{n\in\mathcal{L}}\left[
  \lambda_n^{i,\rho}\Delta\rho_n^i(m_i)
  +\lambda_n^{i,\bar v}\Delta\bar v_n^i(m_i)
  \right].\label{eq:mec}
\end{equation}
The marginal formulation separates lane-level congestion sensitivity from the predicted state changes associated with individual lane choices. The price $\lambda_n^i$ expresses how the macroscopic objective responds to changes in density and speed, while $\Delta z_n^i(m_i)$ describes how a candidate lane choice would change those states. Their inner product translates the regional objective into a vehicle-level decision criterion without requiring the vehicle to evaluate the full nonlinear congestion function. This separation allows the congestion objective and the model of state changes to be specified independently and connected through a common density–speed interface, while trajectory execution remains with the onboard controller. 

Equation~\eqref{eq:mec} contains no private-utility term because MAPLE assumes a compliant upper-layer interface: it selects among feasible lane choices using the macroscopic cost that the onboard controller does not observe. Safety, ride comfort, and trajectory-level efficiency remain with the lower-level controller. The price is therefore a virtual, non-monetary signal, defined as a system-cost gradient rather than a payment or revenue instrument. Section~\ref{sec:incentive_alignment} establishes alignment for this compliant decision layer; implementing the signal for noncompliant utility-maximizing agents is outside the present scope.

\subsection{HDV Lane-Change Model}\label{sec:hdv_logit}

Unlike CAVs, HDVs receive no roadside broadcast and therefore do not observe the predicted state $z_n(T_i)$. Their decisions depend only on locally perceivable traffic conditions, proxied by the current macro states $(\rho_m,\bar v_m)$ of the current and adjacent lanes. Let $\pi_n(m)$ denote the share of HDVs currently on lane $n$ that select target lane $m\in\mathcal{M}_n\subseteq\{n-1,n,n+1\}$:
\begin{align}
\pi_n(m)
  = \frac{\exp\!\big(-J_n^{\mathrm{lc}}(m)\big)}
         {\sum_{m'\in\mathcal{M}_n}\exp\!\big(-J_n^{\mathrm{lc}}(m')\big)}, \label{eq:hdv_quantal}
\end{align}
where the lane-level HDV lane-change cost is

\begin{equation}
  J_n^{\mathrm{lc}}(m)
  =\chi_{nm}\Big[c_0
  -\theta_v\underbrace{\tfrac{\bar v_m-\bar v_n}{\bar v_m+\bar v_n}}_{\text{speed benefit}}
  -\theta_\rho\underbrace{\tfrac{\rho_n-\rho_m}{\rho_n+\rho_m+1/L_m}}_{\text{density benefit}}
  +\theta_g\underbrace{d(n\to m)}_{\text{geometry}}\Big],
  \label{eq:hdv_cost}
\end{equation}
where $\chi_{nm}:=\mathbf{1}(m\neq n)$, so lane keeping has zero cost, and $c_0$ captures the baseline propensity to change lanes. The speed- and density-benefit terms quantify the relative advantages of the target lane, with $\theta_v,\theta_\rho\ge0$. The directional code $d(n\to m)\in\{-1,0,+1\}$ indicates a target lane farther from the ramp, lane keeping, or a target lane closer to the ramp, respectively, and $\theta_g$ is its coefficient. Section~\ref{sec:frame_calibration} reports the model's calibration and validation.

\subsection{Integrated Framework of MAPLE}\label{sec:algorithm}

\begin{figure*}[t]
\centering
\includegraphics[width=0.9\textwidth]{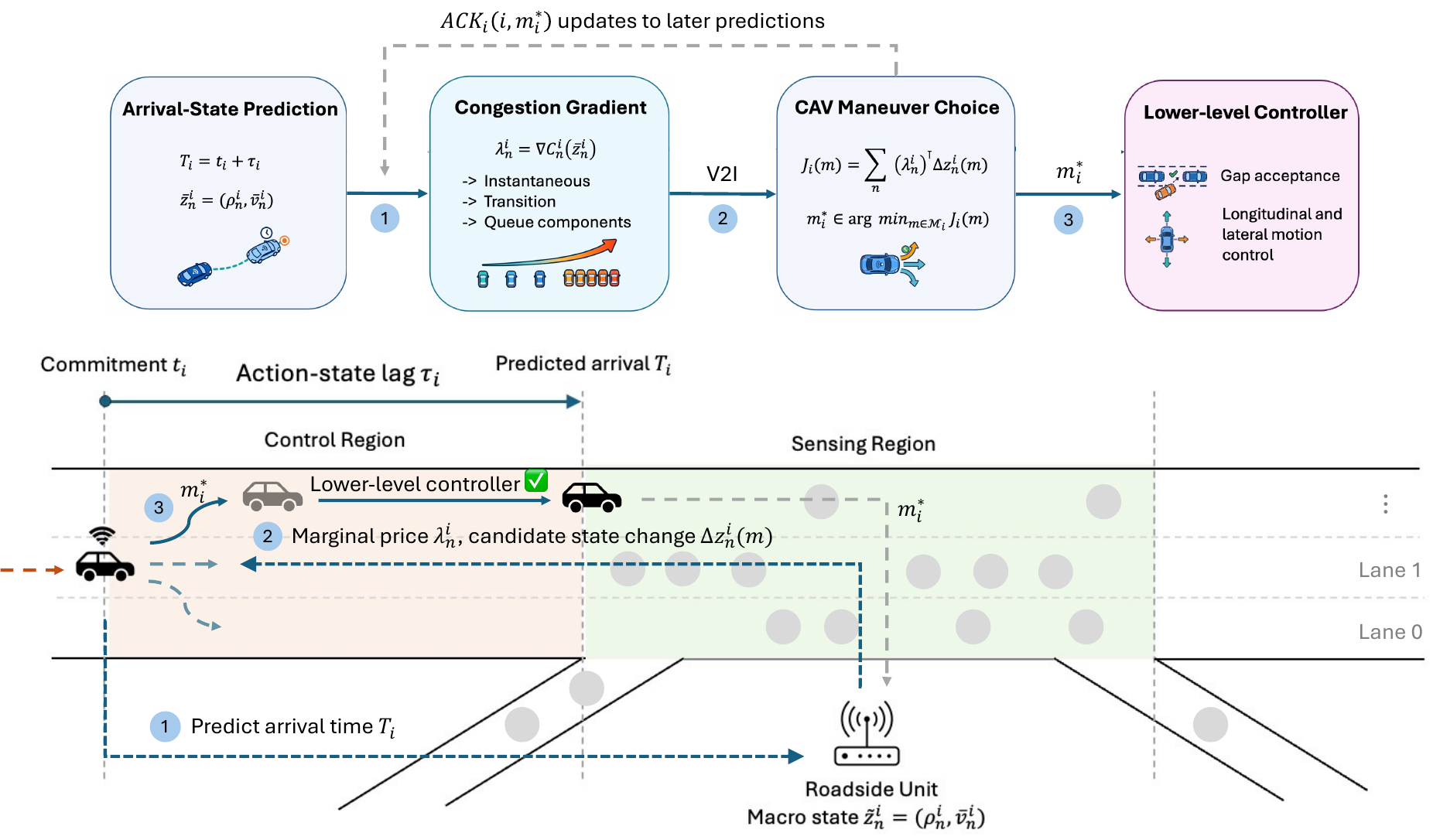}
\caption{MAPLE's sequential coordination protocol. Upon each eligible CAV's entry into the control region, the RSU predicts its arrival-time lane states using current observations and prior commitments, then transmits marginal congestion prices and candidate state changes. The CAV selects the minimum-score lane choice, returns an acknowledgment for subsequent predictions, and passes the lane choice to its lower-level controller for gap acceptance and motion control.}
\label{fig:algorithm}
\end{figure*}

The \hyperref[alg:maple_protocol]{MAPLE protocol} specifies the division of computation between the regulator and each CAV, as illustrated in Figure~\ref{fig:algorithm}.
For each eligible CAV $i$ in commitment order $\prec$, the
regulator predicts the arrival-time traffic state using
current observations and predecessor commitments, then
transmits the predicted states, marginal prices, and candidate
state changes. The CAV selects the minimum-cost lane choice,
returns $\operatorname{ACK}_i=(i,m_i^\star)$, and passes the selected target lane to its lower-level controller for execution.
The regulator incorporates this commitment into subsequent
predictions without revisiting earlier decisions, completing
coordination in a single forward pass. With at most three
candidate lane choices per CAV, each downlink packet has payload
$\mathcal{O}(|\mathcal{L}|)$ and each acknowledgment has constant
size, giving a total communication payload of
$\mathcal{O}(N^{\mathrm{CAV}}|\mathcal{L}|)$ when all
$N^{\mathrm{CAV}}$ CAVs participate, with no V2V exchange.


\begin{algorithm}[tbp]
\caption{MAPLE one-pass coordination}
\label{alg:maple_protocol}
\begin{algorithmic}
\Require Calibrated models, roadway geometry, traffic
observations, and available commitments
\Ensure Committed lane choices $\{m_i^\star\}_{i\in\mathcal N^{\mathrm{CAV}}}$

\For{each eligible CAV $i$ in commitment order $\prec$}
    \State \textbf{RSU:} Estimate $T_i$ and construct
    keep-reference prediction using current observations
    and predecessor commitments $m_{\prec i}$.
    \State \textbf{RSU:} Compute marginal prices
    $\lambda_n(T_i)$ and candidate state changes
    $\Delta z_n^i(m)$ for
    $m\in{\mathcal M}_i$.
    \State \textbf{RSU:} Transmit the predicted states,
    prices, and candidate state changes to CAV $i$.
    \State \textbf{CAV:} Evaluate $J_i$ over
    $\mathcal M_i$ and select the minimum-cost lane choice
    $m_i^\star$, with deterministic tie breaking.
    \State \textbf{CAV:} Return
    $\mathrm{ACK}_i=(i,m_i^\star)$ and pass the selected
    target lane to the lower-level executor.
    \State \textbf{RSU:} Record the commitment for
    subsequent predictions.
\EndFor
\end{algorithmic}
\end{algorithm}

\section{Validity and Efficiency of MAPLE}
\label{sec:incentive_alignment}

This section establishes how closely MAPLE's marginal lane-choice
score represents the nonlinear predicted congestion cost and
how the resulting best responses can be computed sequentially.
We first bound the errors in lane-choice comparisons and selection.
We then establish single-pass coordination and identify when
a selected lane choice reduces the predicted congestion cost
relative to keeping the current lane.
The analysis concerns the compliant upper-layer interface of
Section~\ref{sec:cost_model}.

\subsection{Bounded Alignment with Predicted Congestion Cost}
\label{subsec:bounded_alignment}

Fix CAV $i$, its predecessor commitments $m_{\prec i}$, and
a finite nonempty candidate set $\mathcal M_i$.
Observations, lag $\tau_i$, predecessor commitments,
HDV predictions, and calibrated parameters are shared
across candidates and held fixed when differentiating
the cost. Write
\begin{equation}
    \bar z_n^{\,i}
    :=
    z_n(T_i)\big|_{m_{\prec i},\mathrm{keep}},
    \qquad
    \lambda_n^i
    :=
    \nabla_{z_n}C_n^{\mathrm{total}}(\bar z_n^{\,i}).
    \label{eq:agent_reference_state}
\end{equation}
The reference includes ego occupancy in its current lane.
A candidate lane choice transfers that occupancy according to
Equation~\eqref{eq:marginal_contribution}; keep has zero
perturbation. The nonlinear predicted cost and marginal
score are
\begin{align}
    \mathcal C_i(m_i;m_{\prec i})
    &:=
    \sum_{n\in\mathcal L}
    C_n^{\mathrm{total}}
    \bigl(\bar z_n^{\,i}+\Delta z_n^i(m_i)\bigr),
    \label{eq:local_nonlinear_congestion}\\
    J_i(m_i;m_{\prec i})
    &:=
    \sum_{n\in\mathcal L}
    (\lambda_n^i)^\top\Delta z_n^i(m_i).
    \label{eq:mec_as_agent_cost}
\end{align}
Thus,
\begin{equation}
    \mathcal C_i(m_i;m_{\prec i})
    -
    \mathcal C_i(\mathrm{keep};m_{\prec i})
    =
    J_i(m_i;m_{\prec i})
    +
    \mathcal R_i(m_i;m_{\prec i}),
    \label{eq:local_taylor_identity}
\end{equation}
where $\mathcal R_i$ is the linearization remainder and
$J_i(\mathrm{keep})=\mathcal R_i(\mathrm{keep})=0$.
The keep reference is defined even when keep is excluded
from the feasible candidate set.

Assume finite $\tau_i\geq 0$ and nonnegative reference
lateral counts, positive
$L_n,v_n^{\mathrm{free}},q_n^{\max},\rho_{\mathrm{cr}},
\tau_{\mathrm{rel}},\kappa,\eta$, $a>1$, and finite
nonnegative $\delta,\zeta_1,\zeta_2,\zeta_3$.
Observed speeds lie in $[0,v_n^{\mathrm{free}}]$, and
reference and candidate densities lie in
$[0,\rho_n^{\mathrm{jam}}]$ for finite
$\rho_n^{\mathrm{jam}}$; predicted speeds are finite.
We use the continuous form
$C_n^{\mathrm{con}}
=\tau_iL_n\rho_n(1-\bar v_n/v_n^{\mathrm{free}})$
of Equation~\eqref{eq:con_cost}, including at zero speed.
Appendices~\ref{app:remainder_bound}
and~\ref{app:segment_bound} construct nonnegative
radii satisfying
\begin{equation}
    |\mathcal R_i(m_i;m_{\prec i})|
    \leq r_i(m_i),
    \qquad
    r_i(\mathrm{keep})=0.
    \label{eq:remainder_bound}
\end{equation}
The following result applies to any such radius.
We suppress the fixed predecessor commitments
in its statement.

\begin{theorem}[Predicted-cost alignment and selection]
\label{thm:bounded_pairwise_alignment}
For any $m_i',m_i''\in\mathcal M_i$,
\begin{equation}
    \left|
    \bigl[J_i(m_i')-J_i(m_i'')\bigr]
    -
    \bigl[\mathcal C_i(m_i')-\mathcal C_i(m_i'')\bigr]
    \right|
    \leq r_i(m_i')+r_i(m_i'').
    \label{eq:pairwise_alignment}
\end{equation}
Let
$m_i^\star\in\arg\min_{m_i\in\mathcal M_i}J_i(m_i)$
and define
\begin{equation}
    \mathcal B_i
    :=
    \max\!\left(
    \{0\}\cup
    \left\{
    J_i(m_i^\star)-J_i(m_i)
    +r_i(m_i^\star)+r_i(m_i):
    m_i\in\mathcal M_i\setminus\{m_i^\star\}
    \right\}
    \right).
    \label{eq:score_gap_regret_radius}
\end{equation}
Then
\begin{equation}
    0
    \leq
    \mathcal C_i(m_i^\star)
    -
    \min_{m_i\in\mathcal M_i}\mathcal C_i(m_i)
    \leq \mathcal B_i
    \leq
    r_i(m_i^\star)
    +
    \max_{m_i\in\mathcal M_i}r_i(m_i).
    \label{eq:local_system_regret}
\end{equation}
If $\mathrm{keep}\in\mathcal M_i$, then
\begin{equation}
    \mathcal C_i(m_i^\star)
    -
    \mathcal C_i(\mathrm{keep})
    \leq
    J_i(m_i^\star)+r_i(m_i^\star)
    \leq r_i(m_i^\star).
    \label{eq:bounded_keep_degradation}
\end{equation}
Moreover,
\begin{equation}
    J_i(m_i')-J_i(m_i'')
    <
    -r_i(m_i')-r_i(m_i'')
    \quad\Longrightarrow\quad
    \mathcal C_i(m_i')<\mathcal C_i(m_i'').
    \label{eq:certified_system_descent}
\end{equation}
\end{theorem}

The proof is given in Appendix~\ref{app:pairwise_alignment}.
The computable bound $\mathcal B_i$ uses the observed
score gaps: candidates separated from the selected lane choice by a larger score margin contribute less to
the regret bound. In particular, $\mathcal B_i=0$
certifies that the selected lane choice minimizes the
nonlinear predicted cost.

Two analytic choices of $r_i$ serve different purposes.
Appendix~\ref{app:remainder_bound} gives an explicit finite
uniform radius $\bar r_i$, valid across admissible reference
states for the fixed lag, observed speeds, and reference
counts. Taking $r_i(m_i)=\bar r_i$ for non-keep lane choices
and $r_i(\mathrm{keep})=0$ recovers the pairwise and
regret bound $\varepsilon_i:=2\bar r_i$.
For an individual prediction,
Appendix~\ref{app:segment_bound} instead bounds derivatives
along each keep-to-candidate state segment to obtain
$r_i^{\mathrm{seg}}(m_i)$. This yields
\begin{equation}
    \varepsilon_i^{\mathrm{seg}}(m_i',m_i'')
    :=
    r_i^{\mathrm{seg}}(m_i')
    +
    r_i^{\mathrm{seg}}(m_i'').
    \label{eq:segment_pairwise_radius}
\end{equation}
Since $r_i^{\mathrm{seg}}(\mathrm{keep})=0$, a sufficient
condition for a reduction relative to keep is
\begin{equation}
    J_i(m_i^\star)+r_i^{\mathrm{seg}}(m_i^\star)<0.
    \label{eq:segment_keep_certificate}
\end{equation}
These bounds quantify the quality of a lane choice selected
using the marginal score: its nonlinear predicted cost
is within $\mathcal B_i$ of the best feasible candidate,
and a sufficiently negative score certifies an improvement
over keep. The certificates are used for offline diagnosis
and do not change the lane-choice rule.
Their guarantees concern the nonlinear predicted congestion
cost at $T_i$; forecast error and lane-change execution error
are not included.

\subsection{Properties of Sequential Best Responses}
\label{subsec:generalized_ordinal}

Consider a finite set of eligible CAVs indexed in commitment
order $1\prec\cdots\prec N^{\mathrm{CAV}}$, with nonempty
finite candidate sets $\mathcal M_i$ fixed during the pass.
At each step, the regulator constructs CAV $i$'s prediction
using the acknowledged predecessor commitments.
The observations and prediction inputs used for that CAV
are held fixed across its candidate comparisons.
Its assigned cost depends on its own lane choice and
predecessor commitments, but not on subsequent choices:
\begin{equation}
    J_i(m_i;m_{\prec i},m_{\succ i})
    =
    J_i(m_i;m_{\prec i}),
    \label{eq:predecessor_only}
\end{equation}
where $m_{\succ i}$ denotes the lane choices of CAVs processed
after $i$.
This condition applies to the assigned costs used for
coordination; observations and predictions may be updated
when processing the next CAV.

\begin{proposition}[Single-pass sequential coordination]
\label{prop:one_pass_pne}
Under the preceding conditions, the recursion
\begin{equation}
    m_i^\star
    \in
    \arg\min_{m_i\in\mathcal M_i}
    J_i(m_i;m_{\prec i}^\star),
    \qquad i=1,\ldots,N^{\mathrm{CAV}},
    \label{eq:one_pass_recursion}
\end{equation}
selects a lane choice for every CAV in one forward pass.
Later commitments do not change the assigned-cost
comparisons for previously processed CAVs, so each
lane-choice problem is solved once.
The total number of candidate cost evaluations is at most
\begin{equation}
    \sum_{i=1}^{N^{\mathrm{CAV}}}|\mathcal M_i|
    \leq 3N^{\mathrm{CAV}}.
    \label{eq:single_pass_evaluation_bound}
\end{equation}
\end{proposition}

The proof is given in Appendix~\ref{app:one_pass_pne}.
The bound counts candidate cost evaluations, excluding
state estimation and prediction at the regulator.
Given the RSU packet, evaluating the marginal scores
requires $\mathcal O(|\mathcal L|)$ arithmetic operations
per CAV. Proposition~\ref{prop:one_pass_pne} establishes
that the sequential procedure can be completed without
revisiting earlier decisions.
Theorem~\ref{thm:bounded_pairwise_alignment} then applies
at each step, conditional on the predecessor commitments
generated by that procedure.

\begin{corollary}[Predicted-cost reduction along the sequence]
\label{cor:sequential_predicted_reduction}
Suppose the conditions of
Theorem~\ref{thm:bounded_pairwise_alignment} hold at each
step of the recursion in
Proposition~\ref{prop:one_pass_pne}.
For any CAV $i$ with $\mathrm{keep}\in\mathcal M_i$,
the selected lane choice satisfies
\begin{equation}
    J_i(m_i^\star;m_{\prec i}^\star)\leq 0.
    \label{eq:sequential_nonpositive_score}
\end{equation}
Let $r_i$ be a valid remainder bound evaluated at
$m_{\prec i}^\star$. Then
\begin{equation}
    \mathcal C_i(m_i^\star;m_{\prec i}^\star)
    -
    \mathcal C_i(\mathrm{keep};m_{\prec i}^\star)
    \leq
    J_i(m_i^\star;m_{\prec i}^\star)+r_i(m_i^\star).
    \label{eq:sequential_predicted_cost_bound}
\end{equation}
Consequently, the selected lane choice strictly reduces
the nonlinear predicted congestion cost relative to
its keep reference whenever
$J_i(m_i^\star;m_{\prec i}^\star)+r_i(m_i^\star)<0$.
\end{corollary}

\begin{proof}
At step $i$, the predecessor commitments
$m_{\prec i}^\star$ are fixed.
Since keep is feasible and has zero marginal score,
Equation~\eqref{eq:one_pass_recursion} gives
Equation~\eqref{eq:sequential_nonpositive_score}.
Applying Equation~\eqref{eq:local_taylor_identity}
and the remainder bound at these commitments yields
Equation~\eqref{eq:sequential_predicted_cost_bound}
and the stated reduction condition.
\end{proof}

Thus, each best response has a nonpositive first-order
congestion impact relative to keep, while the remainder
bound determines when this also certifies a reduction
in the nonlinear predicted cost.
These comparisons use each CAV's own arrival time and
keep-reference prediction. They do not imply monotonic
decrease of a common congestion objective over the entire
sequence or guarantee a reduction in realized traffic delay.

\section{Numerical Experiments} \label{sec:experiment}

The experiments evaluate MAPLE from component validity to system-level performance. Section~\ref{sec:exp_setting} introduces the controlled synthetic weaving section (SYN) and the reconstructed US-101 segment. Section~\ref{sec:frame_calibration} validates the HDV behavior model, macro-state predictor, and congestion objective, and examines the alignment between marginal lane-choice scores and nonlinear predicted costs. Section~\ref{sec:performance_compare} compares traffic efficiency and longitudinal comfort against conventional and coordination-oriented lane-change methods. Sections~\ref{sec:real_scenario} and~\ref{sec:low_level_controller} examine performance across CAV penetration levels on US-101 and compatibility with alternative execution controllers, respectively. Section~\ref{sec:emergency_stop} tests the response to an unannounced emergency stop, while Section~\ref{sec:macro_ablation} isolates the contributions of the congestion-cost components, pricing time, and prediction order. Together, these experiments assess the mechanism’s predictive foundation, coordination benefits, and sensitivity to traffic conditions and execution settings.

\begin{table*}[htbp]
  \centering
  \caption{Geometry of the controlled synthetic scenario (SYN) and the
  replayed US-101 weaving segment.}
  \label{tab:scenario_config}
  \begin{tabular}{@{}l p{0.32\linewidth} p{0.32\linewidth}@{}}
    \toprule
    \textbf{Item} & \textbf{SYN} & \textbf{US-101} \\
    \midrule
    Mainline                 & 4 lanes & 5 lanes \\
    Control region length  & 120~m & 119.50~m, $x = 60.72$--$180.22$~m \\
    On-ramp merge            & $x = 450$~m & $x = 180.22$~m \\
    Sensing region length & 500~m & 209.71~m, $x = 180.22$--$389.93$~m \\
    Off-ramp diverge         & $x = 950$~m & $x = 389.93$~m \\
    Downstream               & 400~m & 249.63~m \\
    \bottomrule
  \end{tabular}
\end{table*}

\subsection{Experiment Setting}\label{sec:exp_setting}

\begin{figure*}[t]
  \centering
  \includegraphics[width=0.45\textwidth]{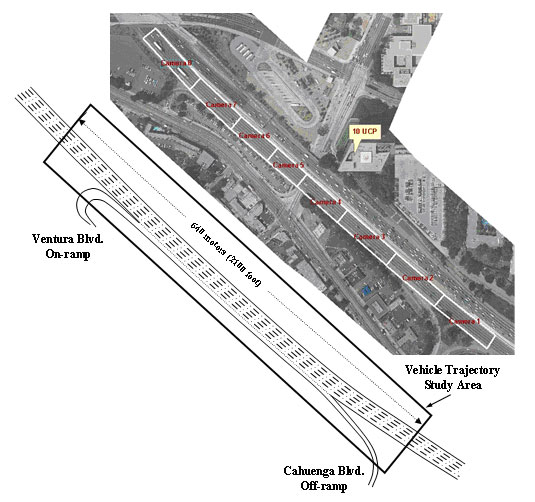}
  \caption{Geometry of the US-101 study site \citep{alexiadis2004next}: the weaving segment between the Ventura Boulevard on-ramp and the Cahuenga Boulevard off-ramp, with five mainline lanes and an auxiliary lane connecting the two ramps.}
  \label{fig:us101}
\end{figure*}

The SYN scenario contains four mainline lanes, an on-ramp merge, and a
downstream off-ramp diverge (Fig.~\ref{fig:syn}); its controlled demands allow
the mechanism to be examined under specified traffic regimes. The US-101
scenario replays the five-lane weaving segment between the Ventura Boulevard
on-ramp and the Cahuenga Boulevard off-ramp during the recorded morning peak
(Fig.~\ref{fig:us101})~\citep{alexiadis2004next}. Table~\ref{tab:scenario_config}
summarizes the two geometries.

The six SYN demand scenarios in Table~\ref{tab:demand_scenarios} cover three steady regimes, namely free flow (D1), near capacity (D2), and sustained congestion (D3), and three transient regimes: congestion onset (D4), dissipation (D5), and an on-ramp surge (D6). Simulations use a 0.5 s time step and run for 390 s, with performance evaluated from 60 to 390 s across 10 random seeds unless stated otherwise. The fundamental diagram, second-order predictor, and SUMO human-driving parameters are calibrated using the MiTra freeway trajectory dataset \citep{chaudhari2025mitra}.
Table~\ref{tab:mitra_calibration} reports the predictor estimates, with $\tau_{\mathrm{rel}}$ representing the effective relaxation time scale of the aggregate lane speed. HDV lane choices are sampled from the logit model calibrated on US-101 data, while the RSU uses the corresponding probabilities to predict expected HDV lateral flows.



\begin{table}[htbp]
  \centering
  \caption{Demand scenarios for SYN experiments. D1--D3 hold demand steady at three levels, producing free-flow, near-capacity, and sustained-congestion regimes; D4--D6 vary demand over time, producing congestion (D4), congestion dissipation (D5), and on-ramp surge (D6).}
  \label{tab:demand_scenarios}
  \begin{tabular}{@{}l p{0.28\linewidth} p{0.24\linewidth} p{0.26\linewidth}@{}}
    \toprule
    \textbf{Demand} & \textbf{Mainline (total, veh/h)} & \textbf{On-ramp (veh/h)} & \textbf{Regime} \\
    \midrule
    D1 & 1,200~veh/h, steady & 450~veh/h, steady & Free flow \\
    D2 & 2,400~veh/h, steady & 900~veh/h, steady & Near-capacity, metastable \\
    D3 & 2,880~veh/h, steady & 1,080~veh/h, steady & Sustained congestion \\
    D4 & 1,600 $\to$ 2,640~veh/h, linear ramp-up over 120--240~s, then hold & 600 $\to$ 990~veh/h & Free $\to$ Congested \\
    D5 & 2,640~veh/h for 0--300~s, then drop to 1,400~veh/h & 990 $\to$ 450~veh/h & Congested $\to$ Free \\
    D6 & 2,000~veh/h, steady & 450 $\to$ 1,200 $\to$ 450~veh/h, pulse during 120--300~s & Ramp surge \\
    \bottomrule
  \end{tabular}
\end{table}

\begin{table}[t]
\centering
\caption{Parameters of the second-order macro-state predictor
(Equations~\ref{eq:rho_pred}--\ref{eq:v_pred}) and the smoothing
parameter of the transitional congestion cost.
The predictor is calibrated using the MiTra freeway trajectory
dataset \citep{chaudhari2025mitra}, with lane-level states
measured over the 500~m sensing region and prediction horizons
ranging from 5 to 60~s.
The parameter $\tau_{\mathrm{rel}}$ represents the effective
relaxation time of the aggregate lane speed toward equilibrium
at these spatial and temporal scales.
Both $\kappa$ and $\eta$ are prescribed rather than estimated.}
\label{tab:mitra_calibration}
\renewcommand{\arraystretch}{1.10}
\setlength{\tabcolsep}{5pt}
\begin{tabular}{@{}llrl@{}}
\toprule
Parameter & Symbol & Value & Unit \\
\midrule
Free-flow speed
& $v_{\mathrm{f}}$
& $33.093$
& $\mathrm{m\,s^{-1}}$ \\

Critical density
& $\rho_{\mathrm{cr}}$
& $25.645$
& $\mathrm{veh\,km^{-1}\,lane^{-1}}$ \\

Fundamental-diagram shape
& $a$
& $1.542$
& -- \\

Relaxation time
& $\tau_{\mathrm{rel}}$
& $125.960$
& $\mathrm{s}$ \\

Lane-change speed-drop coefficient
& $\delta$
& $6.451\times10^{-3}$
& -- \\

Density regularization
& $\kappa$
& $1.000$
& $\mathrm{veh\,km^{-1}\,lane^{-1}}$ \\

Speed-drop smoothing parameter
& $\eta$
& $0.010$
& -- \\
\bottomrule
\end{tabular}
\end{table}


\subsection{Framework Component Validation}\label{sec:frame_calibration}
We evaluate the components that connect vehicle behavior to MAPLE's congestion objective: the HDV lane-change model, the macro-state predictor, the congestion cost, and the bounded alignment between lane-choice costs and nonlinear predicted congestion.

\textbf{HDV Lane-Change Model Calibration.}
The HDV logit model is calibrated on 5,463 decision samples from three US-101
periods (7:50--8:05, 8:05--8:20, and 8:20--8:35 a.m.)
\citep{alexiadis2004next}. Parameters are estimated by maximum likelihood and validated using leave-one-period-out (LOPO) cross-validation, with two periods used for estimation and the remaining period for evaluation. We add the speed benefit, density benefit, and geometry terms in Equation~\eqref{eq:hdv_cost} incrementally, and validation results are shown in Table~\ref{tab:us101_hdv_model_comparison}. Although every specification reproduces the keep share within 0.01 percentage points, those without geometry predict a nearly symmetric left--right split and reverse the observed ordering. The full Equation~\eqref{eq:hdv_cost} recovers the directional asymmetry: 2.161\% left and 0.972\% right, compared with observed shares of 2.160\% and 0.970\%. Because MAPLE needs accurate direction-specific shares in $N_n^{\text{in},y}$ and $N_n^{\text{out},y}$, we adopt the full specification of Equation~\eqref{eq:hdv_cost}. Its calibrated parameters are $c_0=4.1479, \theta_v=1.7285, \theta_\rho=1.9791, \theta_g=0.5089$.

\begin{table}[t]
    \centering
    \caption{LOPO validation of the HDV lane-change model on US-101. Entries
    are observed shares and pooled out-of-fold predictions as the speed,
    density, and geometry terms are added incrementally.}
    \label{tab:us101_hdv_model_comparison}
    \begin{tabular}{lccc}
        \toprule
        Model
        & Left (\%)
        & Keep (\%)
        & Right (\%) \\
        \midrule

        Observed
        & 2.160
        & 96.870
        & 0.970 \\
        \midrule

        Speed
        & 1.458
        & 96.873
        & 1.669 \\

        Density
        & 1.472
        & \textbf{96.872}
        & 1.656 \\

        Speed $+$ density
        & 1.444
        & \textbf{96.872}
        & 1.684 \\

        Speed $+$ density $+$ geometry
        & \textbf{2.161}
        & 96.867
        & \textbf{0.972} \\

        \bottomrule
    \end{tabular}
\end{table}

\begin{figure}[t]
  \centering
  \includegraphics[width=0.95\textwidth]{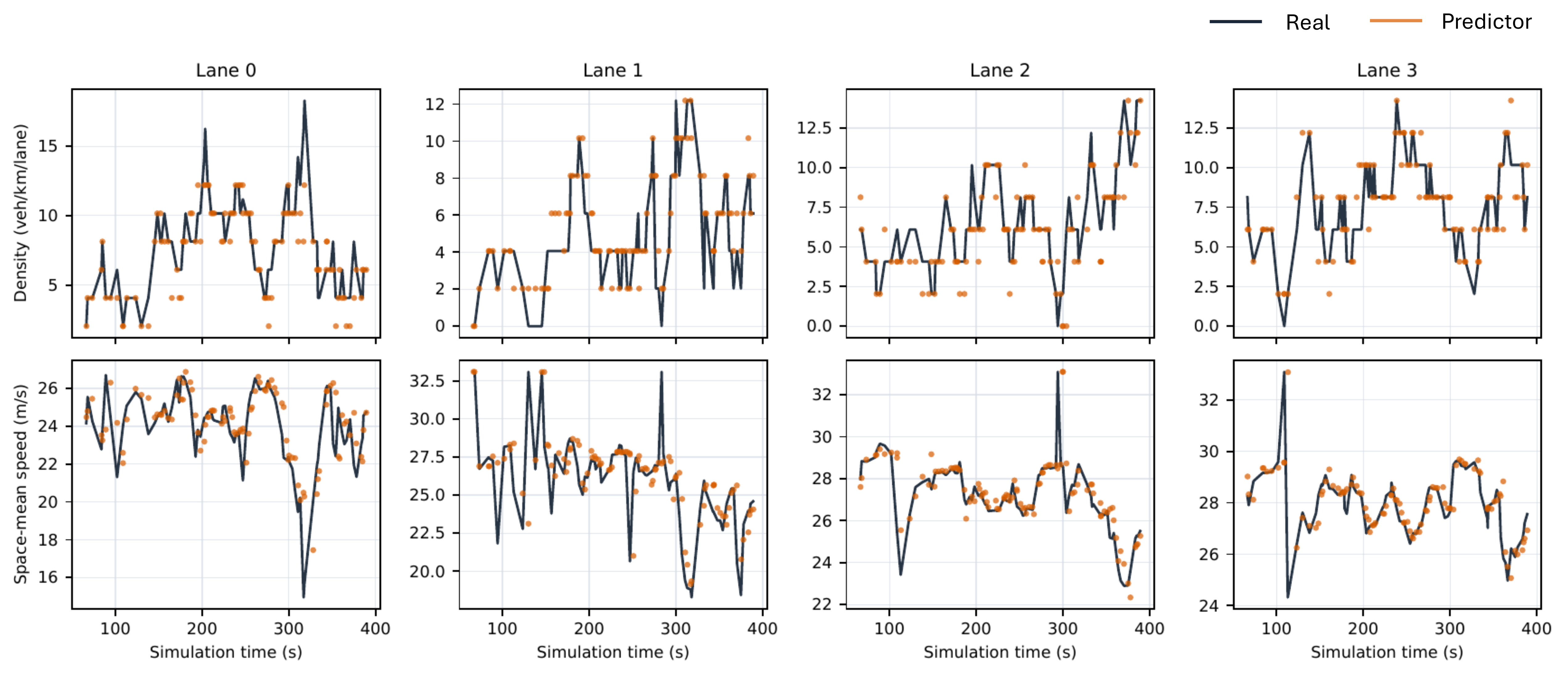}
  \caption{Validation of the macro-state predictor in Section~\ref{sec:predict_macro_state} in Scenario D4. The upper and lower rows show lane density and space-mean speed in the sensing region, respectively. Dark lines connect realized states at times \(T_i\), while orange markers show the corresponding predictions.}
  \label{fig:predictor_validation}
\end{figure}

\textbf{Macro-State Prediction Accuracy.} We evaluate how accurately the macro-state predictor in Section~\ref{sec:predict_macro_state} captures density and speed in the sensing region. When vehicle $i$ enters the control region at $t_i$, Equations~\eqref{eq:rho_pred}--\eqref{eq:v_pred} predict the macro state at $T_i$ using the macro state available at $t_i$ and the lane-change decisions of CAVs and HDVs. Figure~\ref{fig:predictor_validation} compares predicted and realized states in Scenario D4, showing that the predictor captures the main variations in density and speed. Across 60 rollouts, the density and speed mean absolute errors (MAEs) are 1.064 veh/km/lane and 0.900 m/s, respectively. The density predictor in Equation~\eqref{eq:rho_pred} reduces MAE by 26.3\% relative to persistence, whereas the second-order speed predictor in Equation~\eqref{eq:v_pred} performs comparably to persistence, consistent with the limited speed variation over the evaluated prediction horizons.


\textbf{Congestion Cost Calibration and Validation}. We calibrate the three weights $\zeta_1,\zeta_2,\zeta_3$ in the congestion cost $C_n^{\text{total}}$ in Equation~\eqref{eq:total_cost} using the US-101 dataset. To capture congestion accumulated beyond the macro-state prediction horizon, we define the calibration target as the aggregate delay in lane $n_i$ over $[t_i,T_i+20\ \mathrm{s}]$: $
Y_i=\int_{t_i}^{T_i+20\,\mathrm{s}}
L_{n_i}\rho_{n_i}(s)
\left[1-\frac{\bar v_{n_i}(s)}{v_{n_i}^{\mathrm{free}}}\right]_{+}
\,\mathrm{d}s.
$ The weights are estimated jointly by nonnegative least squares with no intercept, with a regularization term $\beta[(\zeta_1-\zeta_2)^2+(\zeta_2-\zeta_3)^2]$, where $\beta=0.003$, to discourage large differences between successive weights. The calibrated values are 
\begin{equation}
(\zeta_1,\zeta_2,\zeta_3)=(1.873, 0.985, 0.605).
\end{equation}

LOPO cross-validation evaluates how well the calibrated cost represents the observed aggregate delay $Y_i$. The MAE and RMSE are $29.10$~veh-s and $45.93$~veh-s, respectively, with $R^2=0.882$, a Pearson correlation of $0.953$, and a Spearman correlation of $0.972$. All three weights remain strictly positive across the validation folds and bootstrap replications.

\textbf{Bounded Alignment Check.} We evaluate Theorem~\ref{thm:bounded_pairwise_alignment} across D1--D6. The global bound $\varepsilon_i$ covers every comparison but certifies no pairwise orderings, with a median of $28.108\,\mathrm{veh\cdot s}$ compared with a median absolute discrepancy of $0.04166\,\mathrm{veh\cdot s}$. To examine this conservatism, we additionally compute
a segment-based refinement for each comparison:
$\varepsilon_i^{\mathrm{seg}}(m_i',m_i'')
=r_i^{\mathrm{seg}}(m_i')+r_i^{\mathrm{seg}}(m_i'')$,
where each remainder radius is evaluated along the segment from the keep-reference state to the candidate state. This refinement covers all comparisons, has a median of $0.04823\,\mathrm{veh\cdot s}$, and certifies 92 of the 100 orderings. The selected lane choice $m_i^\star$ also minimizes $\mathcal C_i$ in 58 of 60 decisions (96.7\%). The segment bound certifies a decrease relative to
$\mathrm{keep}$ for 30 of the 32 strict marginal-cost
descent recommendations.

\subsection{Performance Comparison}\label{sec:performance_compare}
We compare MAPLE with conventional and coordination-oriented
lane-change methods in terms of throughput, total delay, queue
length, mean absolute jerk, harsh-braking frequency, and
lane-change count. The conventional methods are:
\begin{itemize}
  \item No lane-change requests (No-LC): CAVs receive no upper-layer
  lane-change requests in the SYN comparison, except for route-required lane changes.

  \item Rule-based lane choice (Rule-based LC)~\citep{gipps1986model}:
  A CAV accepts a singleton route-required action; otherwise,
  a discretionary change requires an IDM acceleration gain
  above $0.2\,\mathrm{m\,s^{-2}}$ and a target-lane follower
  acceleration at or above $-4.0\,\mathrm{m\,s^{-2}}$.

  \item SUMO LC2013~\citep{erdmann2015sumo}: Target lanes are selected
  using strategic and speed-gain motives, with cooperative and
  keep-right motives disabled. The resulting lane-change intentions
  are passed to the common execution interface.

  \item MOBIL~\citep{kesting2007general}: A lane change is selected
  when the ego vehicle's acceleration gain plus the
  politeness-weighted acceleration change of the target-lane
  follower exceeds $0.2\,\mathrm{m\,s^{-2}}$.
  The politeness factor is $0.3$, and the follower's predicted
  acceleration must remain above $-4.0\,\mathrm{m\,s^{-2}}$.
  Our implementation omits the source-lane follower contribution.
\end{itemize}

The coordination-oriented baselines are:
\begin{itemize}
  \item Decentralized MARL~\citep{zhou2022multi}: Each CAV selects
  a lane choice using an independently trained, parameter-shared PPO
  policy. Its inputs include lane densities and speeds, ego lane
  and route class, and estimated arrival time, with a
  route-feasibility mask on the available actions.

  \item Macro--micro game~\citep{yang2025macro}: A macroscopic
  layer jointly selects target lanes based on projected lane-density
  imbalance, a lane-change penalty, and follower disruption.
  In the common-MAPPO comparison, a target-follower braking
  proxy represents the trajectory-interaction cost.

  \item Payment-based cooperation~\citep{lin2019pay}: Candidate lane choices are ranked by the combined utility of the ego vehicle and
  target-lane follower, balancing ego benefit against follower
  disruption. We represent this utility by IDM acceleration
  changes with equal value-of-time weights and a follower-safety
  constraint, without explicit payment negotiation or gap creation.

  \item V2I coalition game (CWS-CG)~\citep{fu2027hierarchical}:
  CAV lane choices are selected jointly through a coalition game
  with distance-weighted speed payoffs and compensation for
  denied requests. The implementation retains individual-rationality
  checks against compensated keep payoffs and uses vehicle gaps
  to approximate local interaction risk.
\end{itemize}

To compare upper-layer lane-choice decisions under a common
execution framework, we implement and adapt all eight baselines
as target-lane selectors. Each baseline, as well as MAPLE, supplies
a target lane to the same frozen Multi-Agent Proximal Policy
Optimization (MAPPO) longitudinal controller. The shared actor
receives the vehicle's kinematic state, the macroscopic states
of its current and target lanes, and the target-lane index
relative to its current lane. It outputs a bounded acceleration
residual added to an IDM reference acceleration. A single checkpoint was selected by mean agent return
across 21 validation conditions spanning three demand scenarios
and all seven training policies. The controller receives no method
identifier and remains frozen across all comparisons.
Training details are provided in~\ref{app:mappo_training}. A common SUMO interface executes 3 s lateral
lane-change requests with safety-gap checks retained.

In the main SYN comparison, each CAV is processed once when first
eligible in the control region. Adjacent candidate lanes are
screened by lane availability and route class. Targets unavailable
on an upstream edge are deferred until the weaving edge;
otherwise, unsuccessful requests retain their targets for
longitudinal control, without generic lateral retries or
upper-layer redecision.
All selectors obtain their method-specific local or aggregate
inputs from contemporaneous SUMO states and lane-level sensing,
without access to realized future trajectories.

\begin{figure*}[t]
  \centering

  \begin{subfigure}[t]{0.49\textwidth}
    \centering
    \includegraphics[width=\linewidth]
      {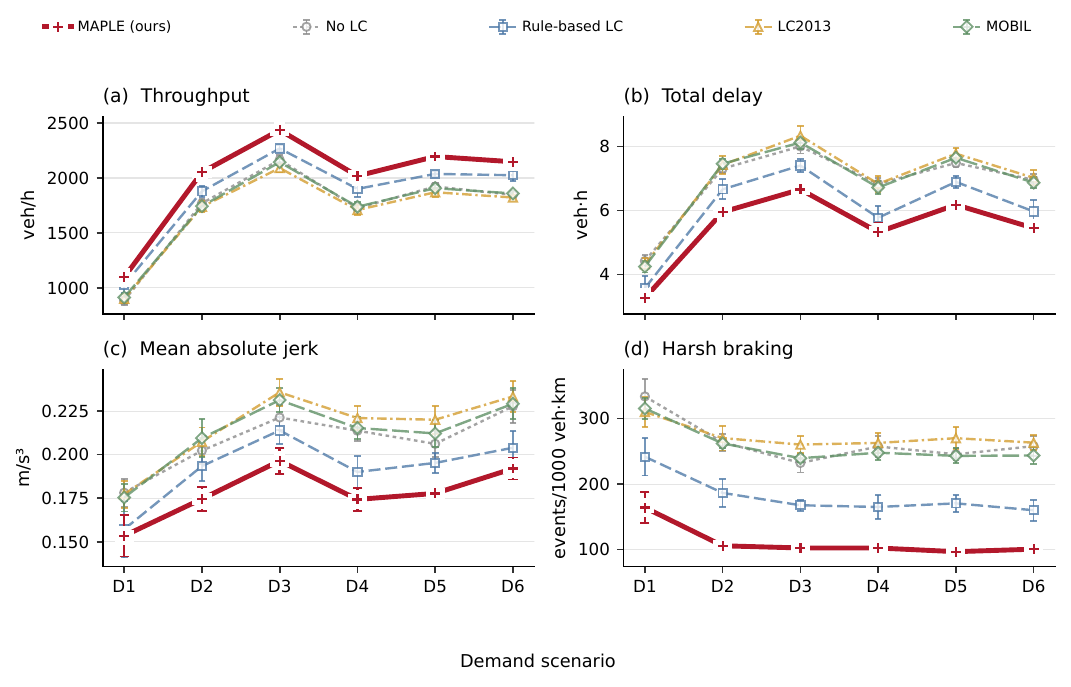}
    \caption{Conventional lane-change baselines.}
    \label{fig:individual}
  \end{subfigure}
  \hfill
  \begin{subfigure}[t]{0.49\textwidth}
    \centering
    \includegraphics[width=\linewidth]
      {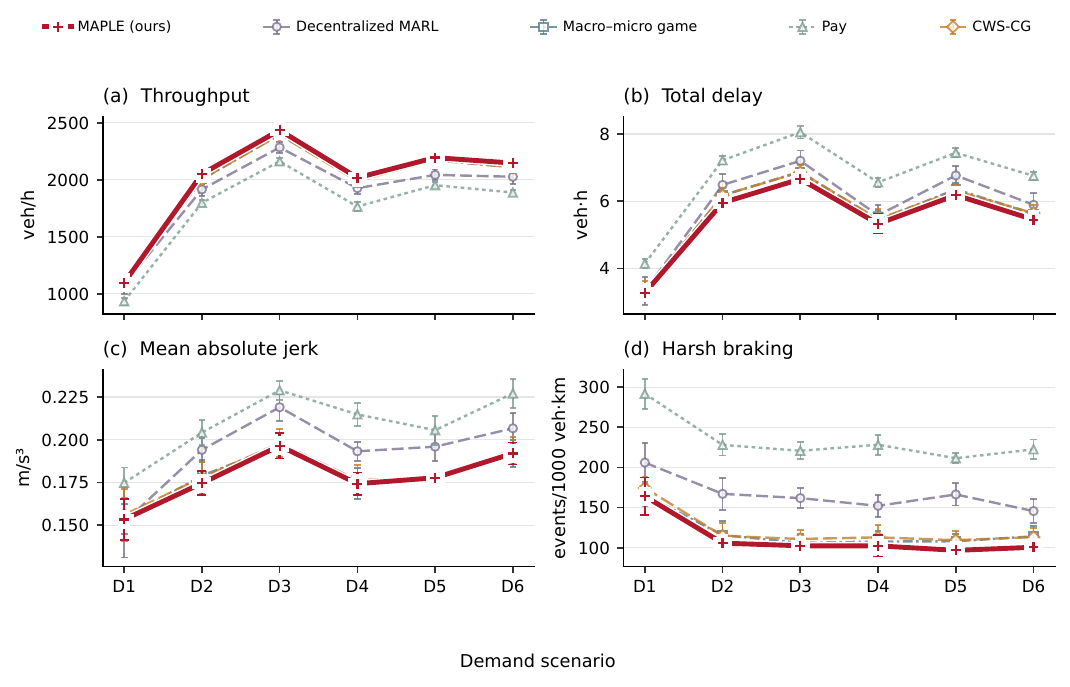}
    \caption{Coordination-oriented lane-change methods.}
    \label{fig:system_oriented}
  \end{subfigure}

  \caption{Performance comparisons in Scenarios D1--D6 at 50\% CAV penetration. MAPLE and the baseline lane-choice methods share the same frozen pretrained MAPPO longitudinal executor: (a) conventional lane-change baselines and (b) coordination-oriented methods. The four panels in each subfigure report throughput, total delay, mean absolute jerk, and harsh-braking frequency. MAPLE achieves the highest mean throughput and the lowest mean delay, absolute jerk, and harsh-braking frequency among the compared methods.}
  \label{fig:performance_comparison}
\end{figure*}

Against the conventional methods, MAPLE increases mean throughput
by 7.3--17.9\% and reduces mean total delay by 9.5--21.3\%
(Fig.~\ref{fig:individual} and Table~\ref{tab:performance}).
Mean absolute jerk and harsh-braking frequency are also lower
than those of all four baselines. Because jerk and harsh braking
are not included in MAPLE's upper-layer cost, these comfort
improvements are indirect outcomes of lane selection under
the shared executor.

MAPLE also achieves the highest mean throughput and the lowest
mean delay, queue length, absolute jerk, and harsh-braking
frequency among the coordination-oriented methods
(Fig.~\ref{fig:system_oriented} and Table~\ref{tab:performance}).
Relative to payment-based cooperation, throughput increases
by 13.8\% and delay decreases by 18.2\%.
The macro--micro game and CWS-CG are the closest alternatives:
MAPLE improves mean throughput by approximately 1.4\% and
reduces mean delay by 2.7--2.8\% relative to these methods.
Against the macro--micro game, throughput and delay improve
jointly in 43 of 60 matched demand--seed cases.
These gains do not coincide with the fewest lane changes.
MAPLE executes an average of 60.0 lane changes per run,
compared with 46.0 for the macro--micro game, 49.5 for CWS-CG,
and 74.6 for decentralized MARL. Lane-change count therefore
provides context for the efficiency and comfort outcomes
rather than serving as a quantity to minimize.

\begin{table}[t]
\centering
\caption{Lane-choice comparison with a common MAPPO executor at 50\% CAV penetration. Throughput is the combined completion rate at the downstream mainline and off-ramp exits. Total delay accumulates time loss relative to free-flow speed over all in-network vehicles. Mean queue is the time-averaged number of vehicles traveling below 0.5~m/s across the network.
Mean absolute jerk is the average absolute acceleration change per unit time. Harsh braking counts contiguous episodes below $-3.0$~m/s$^2$, normalized by vehicle distance traveled. Lane changes are counted per run. Arrows indicate preferred directions, and boldface marks the best corresponding means.}
\label{tab:performance}
\setlength{\tabcolsep}{3pt}
\small
\begin{tabular*}{\textwidth}{@{\extracolsep{\fill}}lrrrrrr@{}}
\toprule
Lane-choice method
& Throughput $\uparrow$
& Delay $\downarrow$
& Queue $\downarrow$
& Abs. jerk $\downarrow$
& Harsh braking $\downarrow$
& Lane changes \\
& (veh/h)
& (veh-h)
& (veh)
& (m/s$^3$)
& (events/1000 veh-km)
& (per run) \\
\midrule
No-LC
& 1718.5 & 6.836 & 61.00 & 0.208 & 265.2 & 19.4 \\
Rule-based LC
& 1856.0 & 6.048 & 52.56 & 0.192 & 182.0 & 57.0 \\
SUMO LC2013
& 1688.0 & 6.953 & 62.37 & 0.216 & 272.9 & 39.6 \\
MOBIL
& 1717.3 & 6.846 & 61.28 & 0.212 & 258.7 & 44.3 \\
\addlinespace[2pt]
Decentralized MARL
& 1879.6 & 5.877 & 50.70 & 0.193 & 166.5 & 74.6 \\
Macro--Micro game
& 1962.9 & 5.625 & 47.76 & 0.179 & 119.7 & 46.0 \\
Payment-based
& 1750.0 & 6.696 & 59.62 & 0.209 & 233.8 & 59.6 \\
CWS-CG
& 1962.7 & 5.633 & 47.78 & 0.180 & 122.6 & 49.5 \\
\midrule
MAPLE
& \textbf{1990.7}
& \textbf{5.474}
& \textbf{46.17}
& \textbf{0.178}
& \textbf{112.0}
& 60.0 \\
\bottomrule
\end{tabular*}
\end{table}

Because the macro--micro game is among the strongest baselines,
we further evaluate MAPLE in a continuous trajectory-game
framework independently adapted from~\citet{yang2025macro}.
In this comparison, the adapted macro--micro selector uses
the planner's computed trajectory-interaction cost, while
MAPLE retains its macroscopic lane-choice objective.
Both selectors share the same lower-layer planning parameters,
SUMO execution, and safety handling. Optimized lateral
trajectories inform the planning calculation, while SUMO
executes the lane changes.
As reported in Table~\ref{tab:macro_micro_upper_replacement},
replacing the adapted selector with MAPLE increases mean
throughput by 0.83\%, reduces total delay by 1.98\%, lowers
harsh-braking frequency by 3.70\%, and increases mean absolute
jerk by 1.50\%. All four differences remain significant
at the 0.05 level after Holm correction, using paired
seed-level differences averaged across D1--D6.
These results support traffic efficiency gains under the shared executor, with mixed effects on longitudinal comfort.

\begin{table}[t]
  \centering
  \caption{Upper-layer replacement under Macro-Micro game's continuous trajectory-game lower layer, adapted
  from~\citet{yang2025macro}. Both selectors use identical lower-layer parameters and SUMO execution.
  Values are averaged over Scenarios D1--D6, and change is relative to the macro--micro game's performance.
  Boldface marks the better mean for each metric.}
  \label{tab:macro_micro_upper_replacement}
  \begin{tabular}{@{}lrrr@{}}
    \toprule
    Metric & Macro--Micro game & MAPLE & Change \\
    \midrule
    Throughput (veh/h)
    & 1819.82 & \textbf{1834.91} & $+0.83\%$ \\
    Total delay (veh-h)
    & 6.5335 & \textbf{6.4040} & $-1.98\%$ \\
    Harsh braking (events/1000 veh-km)
    & 87.22 & \textbf{83.99} & $-3.70\%$ \\
    Mean absolute jerk (m/s$^3$)
    & \textbf{0.1387} & 0.1408 & $+1.50\%$ \\
    \bottomrule
  \end{tabular}
\end{table}

\subsection{Real-Scenario Evaluation}\label{sec:real_scenario}
\begin{figure*}[t]
    \centering
    \begin{subfigure}[t]{0.49\textwidth}
        \centering
        \includegraphics[width=\linewidth]
        {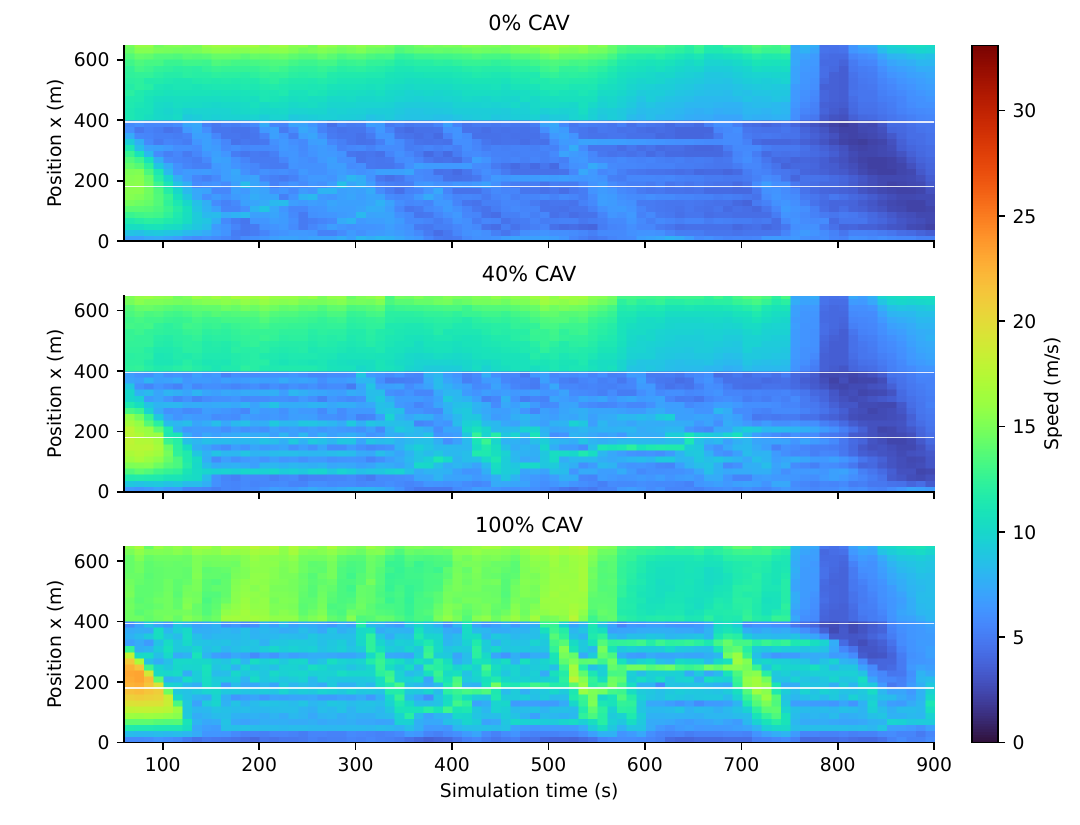}
        \caption{No-LC}
        \label{fig:us101_speed_nolc}
    \end{subfigure}
    \hfill
    \begin{subfigure}[t]{0.49\textwidth}
        \centering
        \includegraphics[width=\linewidth]
        {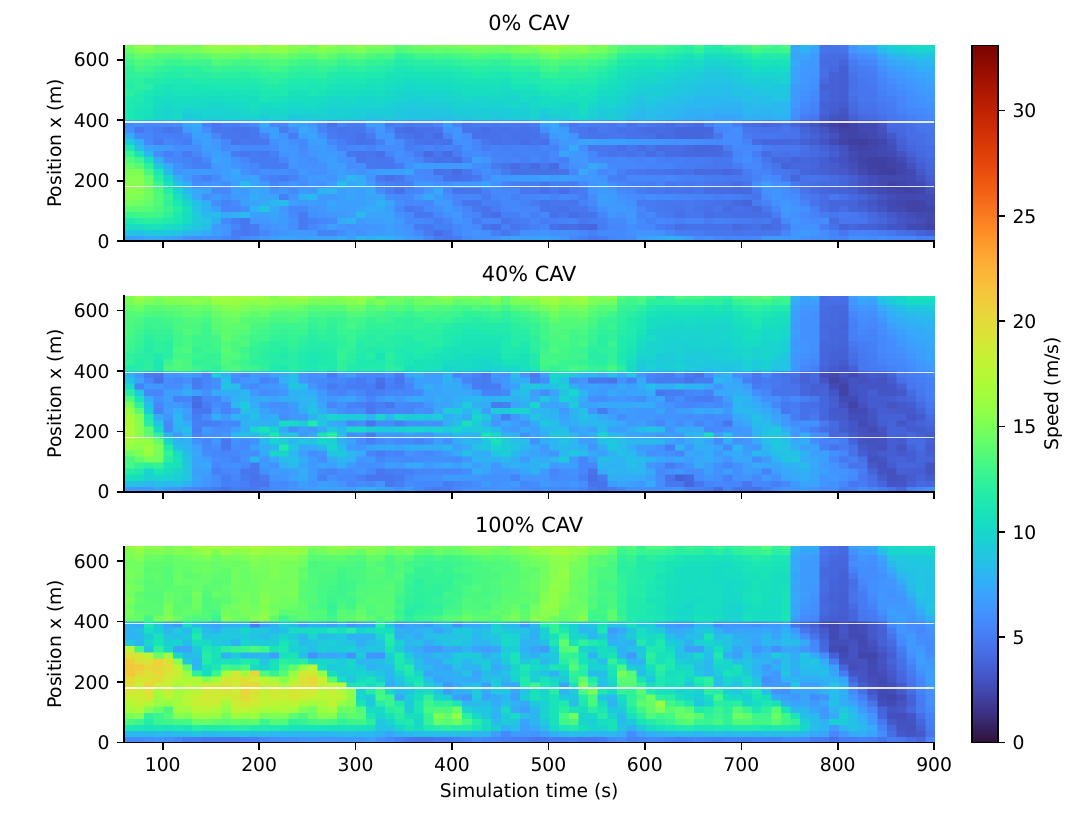}
        \caption{MAPLE}
        \label{fig:us101_speed_maple}
    \end{subfigure}
    \caption{Representative space--time speed contours on the reconstructed US-101 weaving segment under (a) No-LC and (b) MAPLE at 0\%, 40\%, and 100\% mainline CAV penetration. The plots show simulation time 60--900~s for the 07:50--08:05 demand period. Color denotes mean sampled vehicle speed, using a common scale across all panels; the white horizontal lines mark the sensing and weaving-region boundaries. }
    \label{fig:us101_speed_contours}
\end{figure*}

We reconstruct the US-101 weaving scenario using the recorded mainline and on-ramp inflows and off-ramp split ratios. Vehicles entering from the mainline are randomly assigned as CAVs at penetration rates of 0\%, 20\%, 40\%, 60\%, 80\%, and 100\%, while preserving their arrival times, entry lanes, and origin--destination assignments. On-ramp entrants remain HDVs. We compare MAPLE with No-LC at each penetration rate to distinguish the effect of lane-change coordination from changes associated with CAV penetration. Figure~\ref{fig:us101_speed_contours} presents the corresponding space--time speed contours at 0\%, 40\%, and 100\% penetration.

Mean all-vehicle delay decreases with CAV penetration under both methods, but the additional reduction achieved by MAPLE grows with penetration (Table~\ref{tab:us101_paired_cohort}). At 20\%, the methods yield nearly identical mean delays of 245.34~s/veh for No-LC and 245.54~s/veh for MAPLE. At 40\%, 60\%, and 80\%, MAPLE reduces mean delay relative to No-LC by 1.93\%, 5.63\%, and 13.14\%, respectively. At 100\% mainline penetration, mean delay falls from 193.97 to 141.41~s/veh, a 27.10\% reduction. These results indicate that the aggregate benefit of coordination is larger when more mainline vehicles can follow MAPLE's lane recommendations.

The aggregate improvement is accompanied by different outcomes across vehicle classes. Relative to No-LC at the same penetration, MAPLE reduces CAV mean delay by 8.21--28.00\%, whereas HDV mean delay is higher at every nonzero penetration. Although HDV delay generally declines as CAV penetration increases, this trend also occurs under No-LC and does not establish an HDV benefit from MAPLE. The class-specific results therefore reveal a distributional trade-off: MAPLE improves overall efficiency at moderate-to-high penetration, while the remaining HDVs experience higher mean delay than under the corresponding No-LC configuration.

\begin{table*}[t]
\centering
\caption{Mean delay (s/veh) by vehicle class and mainline CAV penetration on the US-101 weaving segment. Delay includes full-trip in-network time loss and insertion waiting, averaged over all input vehicles in each class. HDVs remain at 100\% mainline CAV penetration because on-ramp entrants are HDVs.}
\label{tab:us101_paired_cohort}
\begin{tabular}{lrrrrrr}
\toprule
& \multicolumn{3}{c}{No-LC} & \multicolumn{3}{c}{MAPLE} \\
CAV share & All & CAV & HDV & All & CAV & HDV \\
\midrule
0\% & 264.95 & -- & 264.95 & 264.95 & -- & 264.95 \\
20\% & 245.34 & 260.43 & 241.95 & 245.54 & 239.06 & 246.99 \\
40\% & 228.90 & 248.53 & 217.52 & 224.48 & 224.13 & 224.68 \\
60\% & 215.46 & 230.44 & 197.12 & 203.33 & 203.56 & 203.03 \\
80\% & 204.40 & 218.48 & 165.58 & 177.55 & 181.15 & 167.57 \\
100\% & 193.97 & 206.73 & 52.10 & 141.41 & 148.85 & 59.12 \\
\bottomrule
\end{tabular}
\end{table*}

\subsection{Compatibility of Lower-Level Execution}
\label{sec:low_level_controller}

\begin{figure*}[t]
  \centering
  \includegraphics[width=0.9\textwidth]{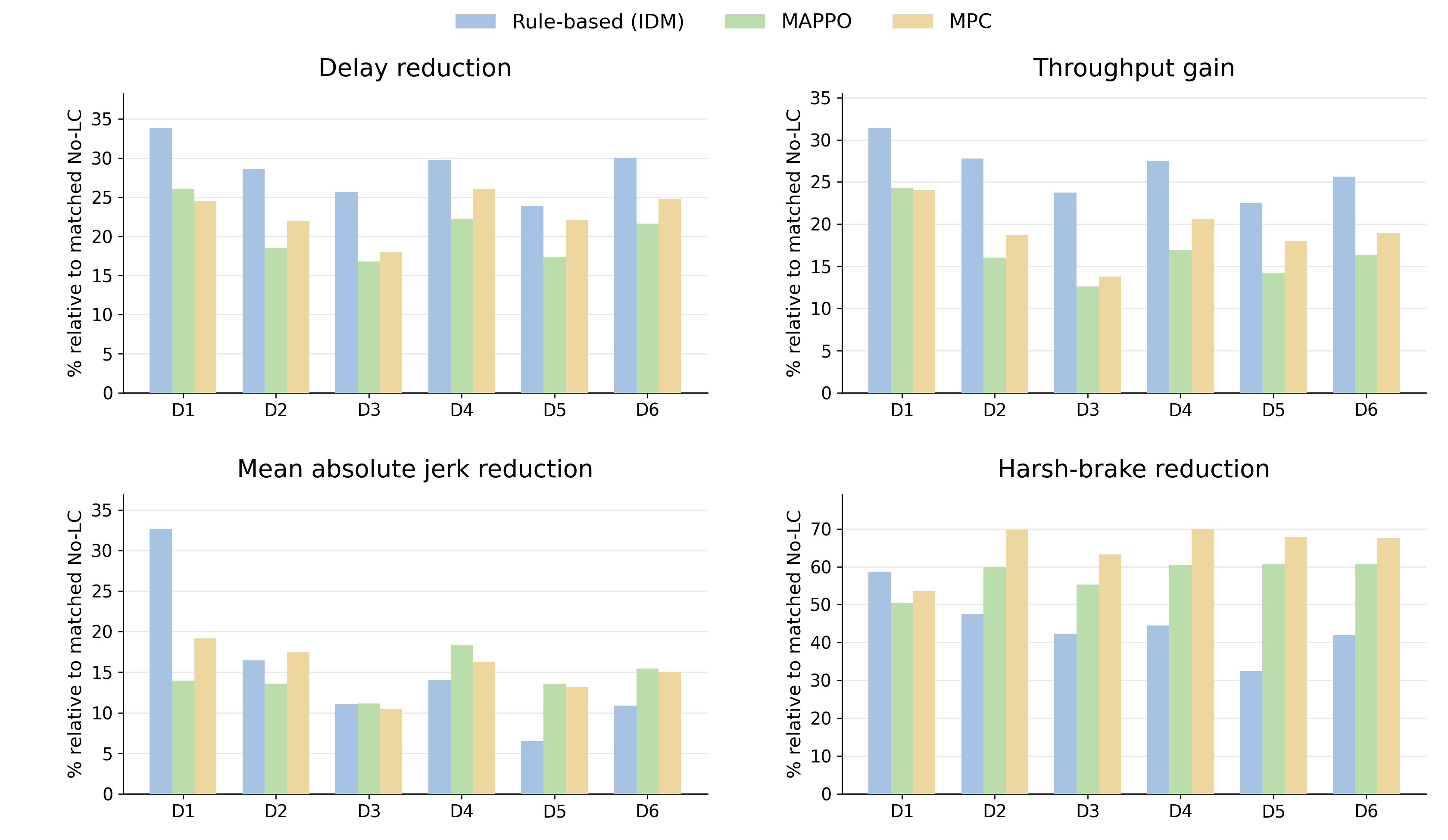}
  \caption{Compatibility of MAPLE with different lower-level controllers in scenarios D1--D6. The evaluated lower-level controllers include a rule-based controller (IDM), MAPPO, and MPC. MAPLE achieves mean improvements in delay, throughput, mean absolute jerk and harsh-braking rate under all three controllers in every evaluated scenario.}
  \label{fig:lower_controller}
\end{figure*}

We evaluate MAPLE with three longitudinal executors: a rule-based IDM controller~\citep{treiber2000congested}, a frozen MAPPO policy, and an MPC controller, using the experimental settings in Section~\ref{sec:exp_setting} and the demand scenarios in Table~\ref{tab:demand_scenarios}. For each executor, MAPLE is compared with a matched No-LC reference under the same demand scenario and simulation seed. Figure~\ref{fig:lower_controller} reports the mean percentage improvements over ten paired seeds, quantifying the incremental benefit of MAPLE within each execution setting.

Across Scenarios D1--D6, MAPLE reduces mean delay and increases mean throughput with all three executors, with improvements ranging from 16.8--33.9\% and 12.6--31.4\%, respectively. These results indicate that its efficiency benefits are not confined to a particular longitudinal executor.

Longitudinal comfort also improves with all three executors, with positive mean reductions in both mean absolute jerk and harsh-braking event rates across all six scenarios. Averaged across scenarios, the mean absolute jerk reductions are 15.3\%, 14.3\%, and 15.3\% for IDM, MAPPO, and MPC, respectively. The corresponding harsh-braking rate reductions are 44.6\%, 57.9\%, and 65.3\%, with MPC yielding the largest relative reduction. When the MPC solver reports failure or returns a non-finite solution, the executor applies a deterministic IDM fallback. Across D1--D6, fallback occurred in 0.0794\% of vehicle-level control calls for MAPLE and 0.0450\% for No-LC during the evaluation.
Reported metrics include these fallback executions. Overall, the results support efficiency and comfort benefits across the tested executors, with greater variation across executors in harsh-braking reductions than in the scenario-averaged mean absolute jerk reductions. 

\subsection{Robustness to an Unannounced Emergency Stop} \label{sec:emergency_stop}
\begin{figure*}[t]
  \centering
  \includegraphics[width=0.5\linewidth]{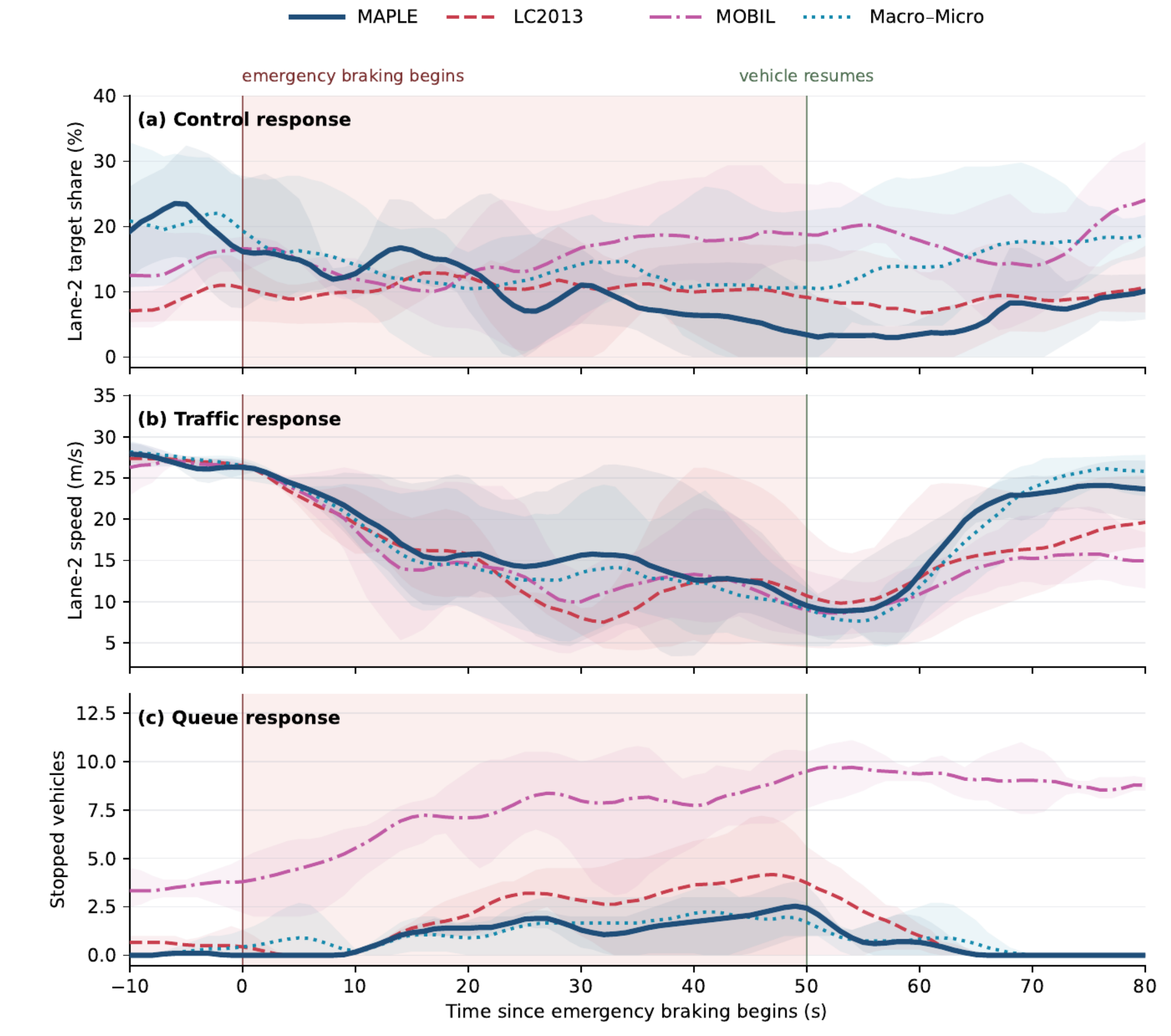}
  \caption{Time-aligned response to an unannounced emergency stop. Time zero
  denotes the onset of emergency braking, and the incident vehicle resumes
  driving at $t=50\,\mathrm{s}$. The panels report (a) the CAV target share for
  the disturbed lane (Lane 2), (b) the mean speed in that lane, and (c) the number of
  stopped vehicles in the sensing region. Curves show the mean over three
  paired seeds after applying a 5-s moving average; shaded bands span the
  seed-wise minimum and maximum. MAPLE more strongly redirects CAV targets
  away from the disturbed lane, sustains a higher lane speed than LC2013 and MOBIL, and limits
  queue formation.}
  \label{fig:emergency}
\end{figure*}

We test MAPLE's response to an unannounced emergency stop in the sensing region. At $t=120\ \mathrm{s}$, an HDV decelerates at $6\ \mathrm{m/s^2}$ until stationary and resumes driving at $t=170 \ \mathrm{s}$; the 50-s disturbance therefore includes both braking and standstill. Under MAPLE, the mean share of CAVs targeting the disturbed lane decreases from $18.6\%$ before the event ($60<t\leq120\ \mathrm{s}$) to $10.3\%$ during the disturbance (Fig.~\ref{fig:emergency}). Its event-period queue area is $63.0\ \mathrm{veh\cdot s}$, which is $44.2\%$, $82.5\%$, and $6.7\%$ lower than under LC2013, MOBIL, and Macro--Micro, respectively. However, relative to Macro--Micro game, MAPLE's smaller queue area accompanies $1.3\%$ lower throughput and a $21.0\%$ higher high-jerk event rate per vehicle-kilometer, indicating a trade-off among queue mitigation, throughput, and comfort. 

\subsection{Component Ablation}
\label{sec:macro_ablation}

We examine how the congestion-cost components and macro-state prediction
contribute to MAPLE. For the two non-instantaneous cost components in
Equation~\eqref{eq:total_cost}, we use the QVDF and polynomial
arrival-queue model of~\citet{zhou2022meso} as a controlled reference.
Ordering accuracy measures the proportion of matched state pairs for
which the cost assigns a higher value to the state with greater
subsequent QVDF delay over a 15-min horizon.

\begin{figure*}[!t]
  \centering
  \begin{subfigure}[b]{0.3\linewidth}
    \centering
    \includegraphics[width=\linewidth]
      {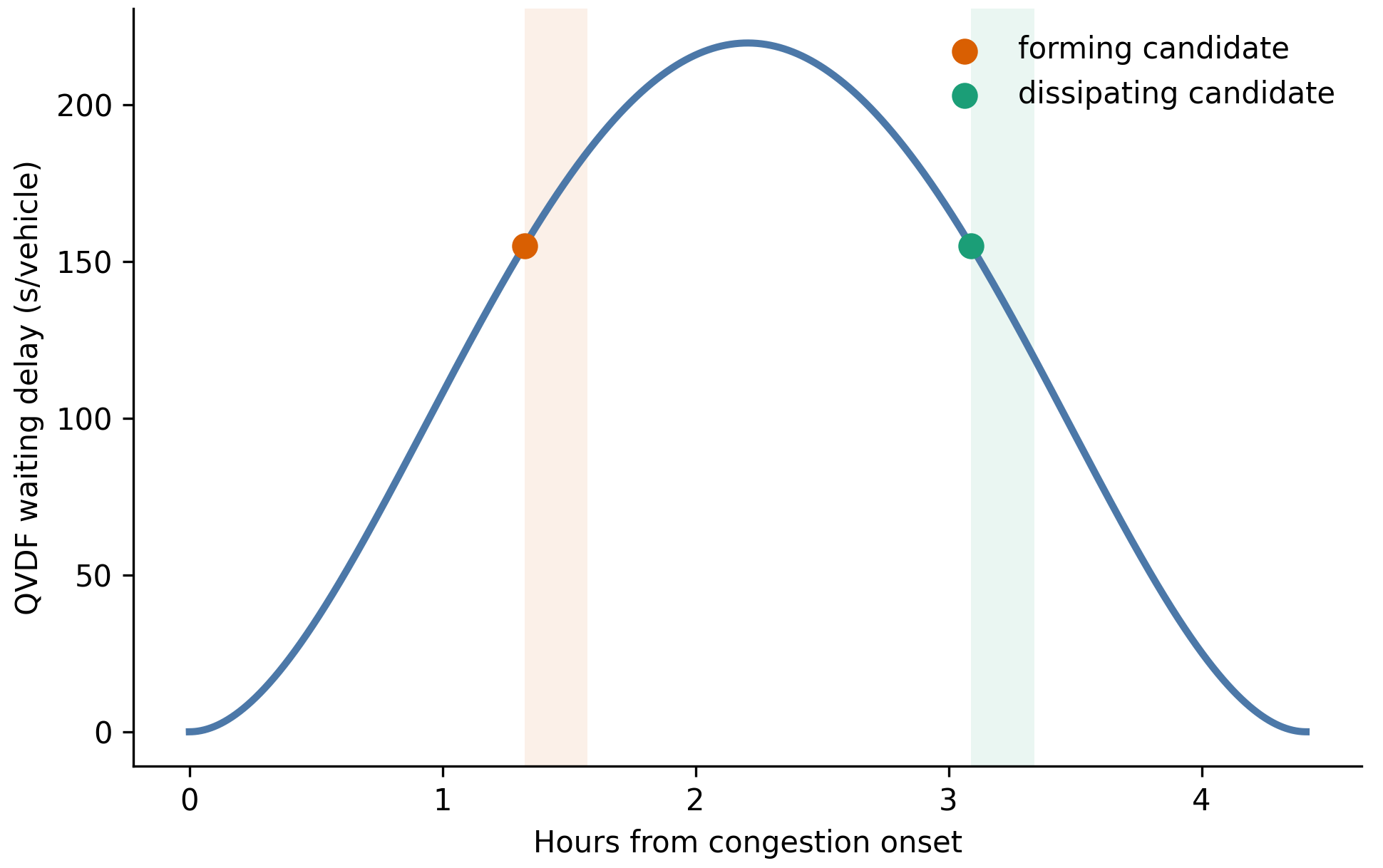}
    \caption{}
    \label{fig:qvdf_transition_pairs}
  \end{subfigure}
  \hspace{0.03\linewidth}
  \begin{subfigure}[b]{0.28\linewidth}
    \centering
    \includegraphics[width=\linewidth]
      {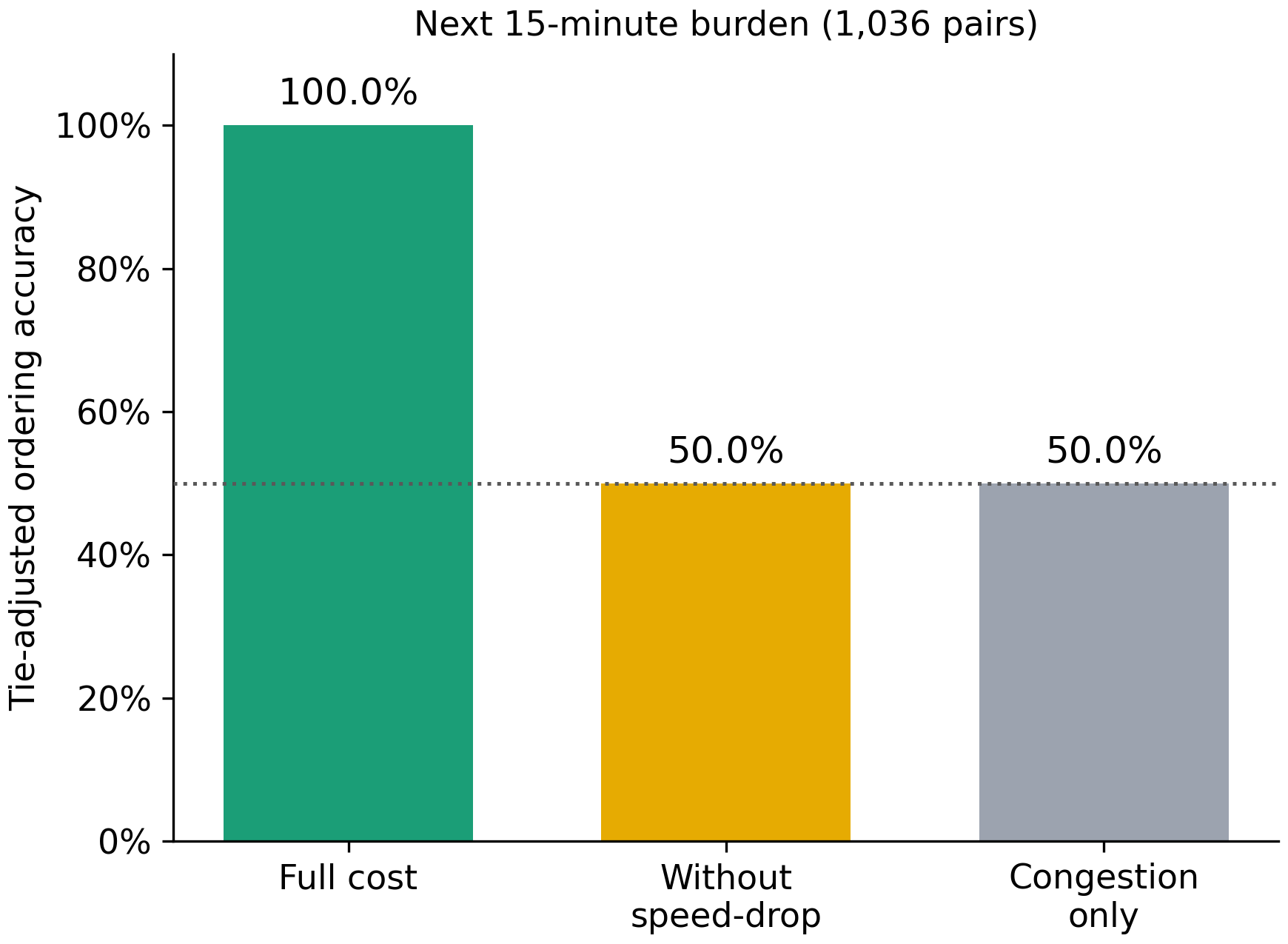}
    \caption{}
    \label{fig:qvdf_transition_acc}
  \end{subfigure}

  \medskip

  \begin{subfigure}[b]{0.3\linewidth}
    \centering
    \includegraphics[width=\linewidth]
      {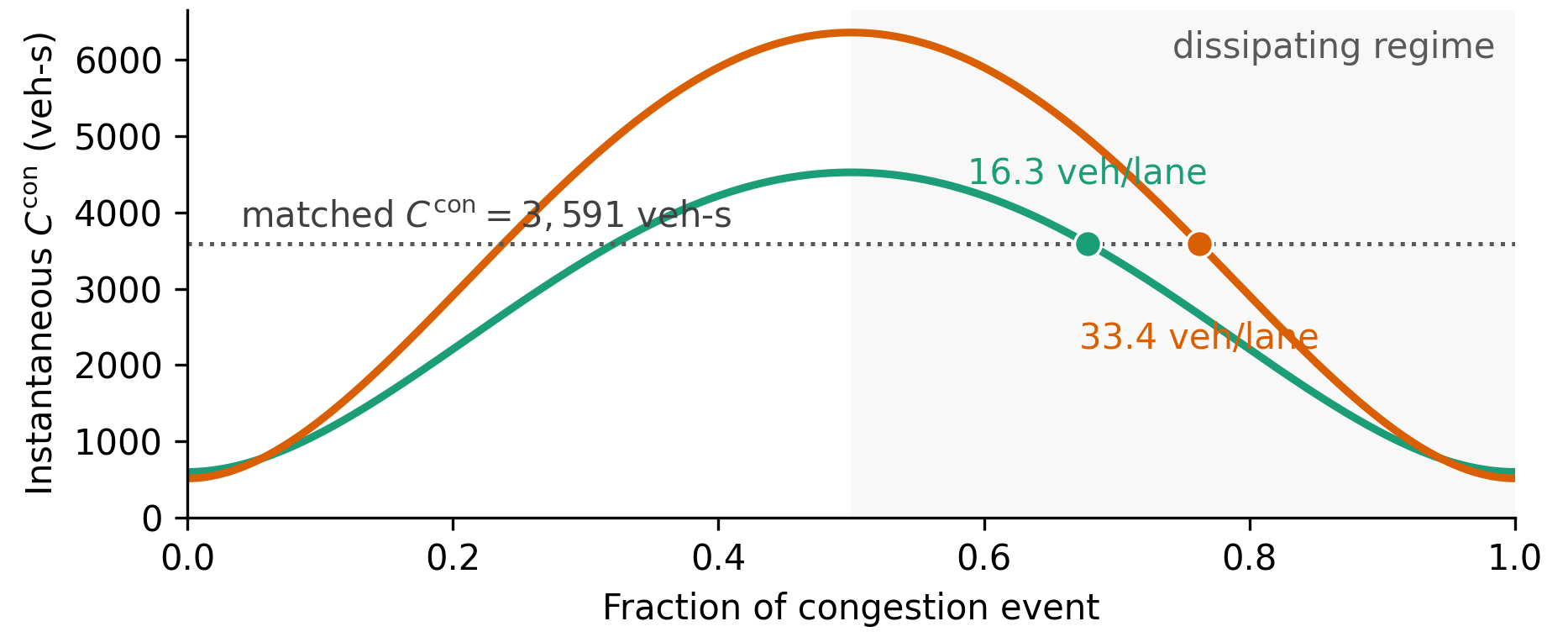}
    \caption{}
    \label{fig:qvdf_queue_pairs}
  \end{subfigure}
  \hspace{0.03\linewidth}
  \begin{subfigure}[b]{0.28\linewidth}
    \centering
    \includegraphics[width=\linewidth]
      {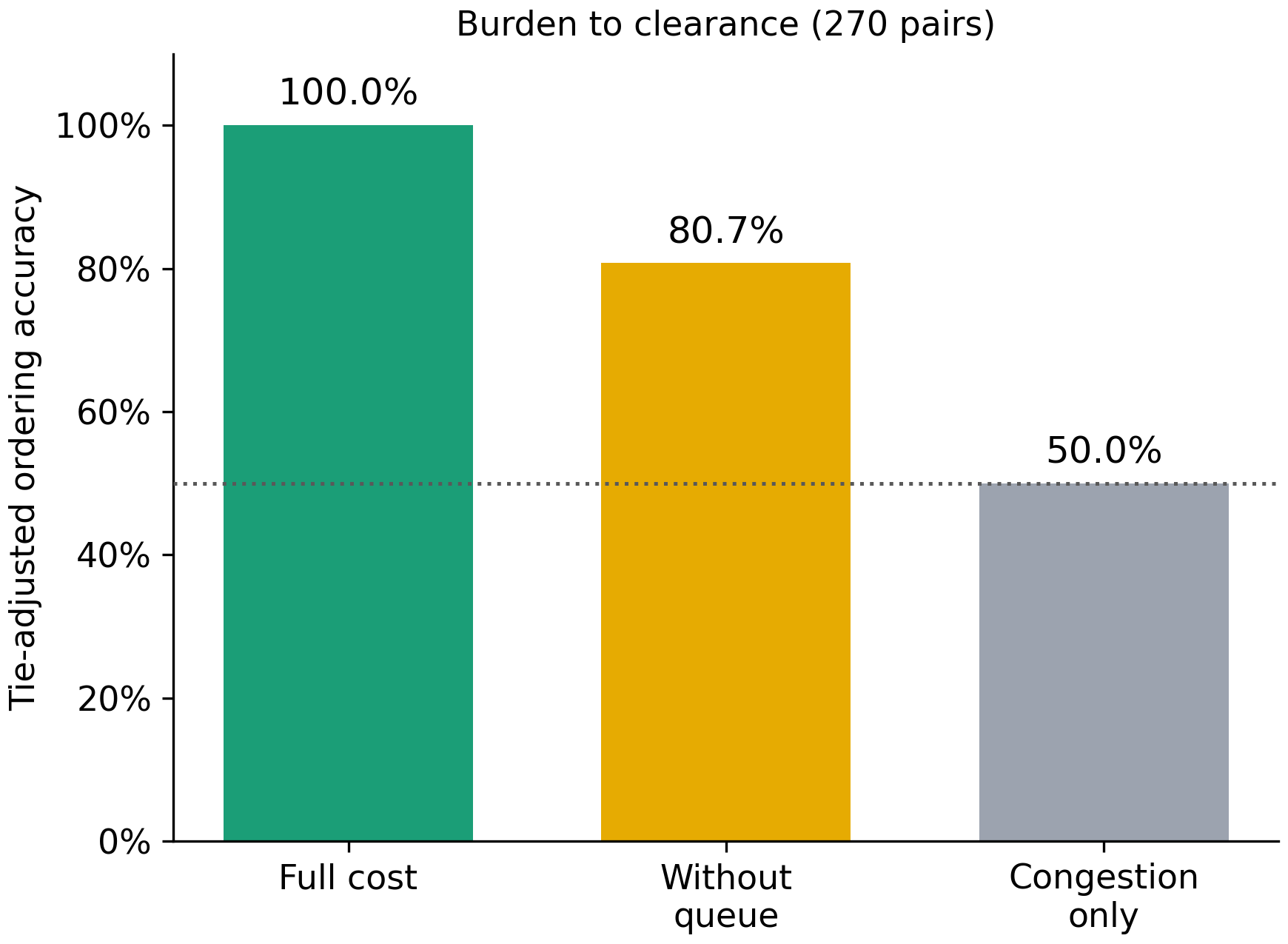}
    \caption{}
    \label{fig:qvdf_queue_acc}
  \end{subfigure}

  \caption{Congestion-cost component ablation under the controlled QVDF reference model. (a) A forming--dissipating pair matched on instantaneous congestion and queue magnitude; shaded windows indicate the subsequent 15 minutes. (b) Ordering accuracy for the next-15-minute QVDF waiting burden over 1,036 forming--dissipating pairs. (c) Two dissipating states matched at $C_n^{\mathrm{con}}=3{,}591$~veh-s, with residual queues of 16.3 and 33.4~veh/lane. (d) Ordering accuracy for QVDF residual waiting burden to clearance over 270 pairs in the top decile of residual-queue contrast.}
  \label{fig:qvdf_ablation}
\end{figure*}

We first examine whether the transitional cost
$C_n^{\mathrm{drop}}$ distinguishes forming from dissipating
congestion when the instantaneous congestion cost
$C_n^{\mathrm{con}}$ and queue magnitude are matched.
Across 1,036 QVDF-based pairs, the full cost ranks the subsequent
15-min waiting burden with 100.0\% accuracy. Removing
$C_n^{\mathrm{drop}}$ or using $C_n^{\mathrm{con}}$ alone
leaves every pair tied, yielding 50.0\% accuracy with half
credit for ties (Fig.~\ref{fig:qvdf_ablation}(a,b)).
Thus, the transitional cost captures differences in future
waiting burden associated with congestion formation and recovery.

We then examine whether the residual congestion cost
$C_n^{\mathrm{que}}$ distinguishes the remaining waiting burden
of dissipating states with the same instantaneous congestion cost
but different residual queues. Across 270 pairs in the top decile
of residual-queue contrast, the full cost ranks waiting burden
to clearance with 100.0\% accuracy, compared with 80.7\% without
$C_n^{\mathrm{que}}$ and 50.0\% with $C_n^{\mathrm{con}}$ alone
(Fig.~\ref{fig:qvdf_ablation}(c,d)).
Together, these controlled tests support the complementary roles
of the transitional and residual congestion costs beyond
instantaneous congestion.

We examine pricing time and prediction order in Scenarios D2,
D4, and D6 using the same experimental settings and frozen
MAPPO executor as the main comparison.
The \textit{Current} variant omits longitudinal state extrapolation
and speed relaxation when evaluating congestion costs, while the
\textit{First-order} variant replaces Equation~\eqref{eq:v_pred}
with the equilibrium speed at the predicted density.
Arrival-state pricing increases throughput by 0.32\% and reduces
delay and harsh-braking frequency by 0.22\% and 3.62\%,
respectively, while increasing mean absolute jerk by 0.22\%
(Table~\ref{tab:prediction_ablation}, Panel~A). Second-order prediction increases throughput by 1.08\% and
reduces delay, mean absolute jerk, and harsh-braking frequency
by 1.61\%, 1.89\%, and 7.28\%, respectively
(Table~\ref{tab:prediction_ablation}, Panel~B).

\begin{table}[htb]
\centering
\caption{Ablation of pricing time and prediction order in
Scenarios D2, D4, and D6 under the main experimental settings.
Values are mean $\pm$ SD across ten seeds after equal averaging
across scenarios within each seed. }
\label{tab:prediction_ablation}
\small
\setlength{\tabcolsep}{5pt}
\begin{tabular}{@{}lccc@{}}
\toprule
\multicolumn{4}{@{}l}{\textbf{Panel A: Pricing time}} \\
\addlinespace[3pt]
Metric & Current-state & Arrival-state & Relative change \\
\midrule
Throughput (veh/h)
& $2065.82 \pm 54.65$
& $2072.36 \pm 50.02$
& $+0.32\%$ \\

Total delay (veh-h)
& $5.5899 \pm 0.3145$
& $5.5773 \pm 0.3029$
& $-0.22\%$ \\

Mean absolute jerk (m/s$^3$)
& $0.17992 \pm 0.00818$
& $0.18031 \pm 0.00747$
& $+0.22\%$ \\

Harsh braking (events/1000 veh-km)
& $106.78 \pm 14.84$
& $102.91 \pm 14.15$
& $-3.62\%$ \\

\midrule
\multicolumn{4}{@{}l}{\textbf{Panel B: Prediction order}} \\
\addlinespace[3pt]
Metric & First-order & Second-order & Relative change \\
\midrule
Throughput (veh/h)
& $2050.18 \pm 56.98$
& $2072.36 \pm 50.02$
& $+1.08\%$ \\

Total delay (veh-h)
& $5.6687 \pm 0.3230$
& $5.5773 \pm 0.3029$
& $-1.61\%$ \\

Mean absolute jerk (m/s$^3$)
& $0.18377 \pm 0.01004$
& $0.18031 \pm 0.00747$
& $-1.89\%$ \\

Harsh braking (events/1000 veh-km)
& $110.99 \pm 13.26$
& $102.91 \pm 14.15$
& $-7.28\%$ \\
\bottomrule
\end{tabular}
\end{table}

\section{Conclusion}\label{sec:conclusion}

This paper presented MAPLE, a Pigouvian-inspired framework
that connects macroscopic congestion objectives with individual
CAV lane-change decisions through sequential best responses.
Predicted lane-level congestion gradients and state changes induced by lane choices define the marginal congestion cost used by each
CAV. Earlier commitments inform subsequent predictions, while
later choices do not alter earlier assigned costs, enabling
coordination in a single forward pass through a one-shot V2I
exchange per CAV. The framework incorporates expected HDV
movements and leaves lane-change execution to existing onboard
controllers. The analysis establishes that coordination requires
at most three candidate cost evaluations per CAV and bounds
the discrepancy between marginal scores and nonlinear predicted
costs. These bounds yield selection-regret guarantees and
sufficient conditions under which sequentially selected
lane choices reduce predicted congestion cost relative to their
keep references.

Experiments across six synthetic demand regimes demonstrate
mean delay reductions of 9.5--21.3\% and throughput gains of
7.3--17.9\% over four conventional lane-change methods.
MAPLE also achieves the best mean efficiency and longitudinal
comfort metrics among the evaluated coordination-oriented
methods under the common MAPPO executor.
On the reconstructed US-101 segment, coordination provides
additional aggregate delay reductions at moderate-to-high
mainline CAV penetration, reaching 27.1\% relative to the
matched No-LC baseline at 100\% mainline penetration.
Comparisons with IDM, MAPPO, and MPC further demonstrate
efficiency benefits across different execution controllers.
Component evaluations support the complementary roles of
transition direction and residual queues in congestion-cost
construction, while prediction ablations show additional
mean benefits from retaining speed as an independent
macroscopic state. These results demonstrate that sequential
lane choices informed by predicted marginal congestion costs
can improve traffic efficiency while remaining compatible
with different vehicle-level controllers.

Future work will extend MAPLE to account explicitly for
uncertainty in traffic prediction and lane-change execution.
Incorporating these uncertainties into the alignment bounds
could support more reliable lane selection, while
event-triggered re-decision could accommodate changing
traffic conditions and gap availability.
Further extensions include coordinating successive bottlenecks,
integrating lane-change signals with ramp metering and
variable speed limits, and examining how aggregate efficiency
gains can be distributed more evenly between CAVs and HDVs.

\section*{CRediT authorship contribution statement}
\textbf{Kexin Wang:} Writing -- review and editing, Writing -- original draft, Methodology, Formal analysis, Conceptualization;
\textbf{Zehao Wang:} Writing -- review and editing, Software, Validation;
\textbf{Gavin Huang:} Investigation, Methodology;
\textbf{Jiachen Li:} Supervision, Validation;
\textbf{Ruolin Li:} Supervision, Methodology, Conceptualization, Validation.

\section*{Acknowledgments}
This work was supported by the U.S. National Science Foundation under Award No. 2623936. The authors also acknowledge the computing resources provided through the Lambda Research Grant.

\section*{Data availability}
The public datasets used in this study are cited in the article.
Simulation results are available from the corresponding author
upon reasonable request.

\section*{Declaration of competing interest}
The authors declare that they have no known competing financial interests or personal relationships that could have appeared to influence the work reported in this paper.

\section*{Declaration of generative AI and AI-assisted technologies in the manuscript preparation process}
During the preparation of this manuscript, the authors used ChatGPT (OpenAI) and Claude (Anthropic) to assist with language editing and improve the clarity of presentation. After using these tools, the authors reviewed and edited the content as needed and take full responsibility for the content of the published article.

\bibliographystyle{elsarticle-harv}
\bibliography{ref}


\FloatBarrier
\appendix
\renewcommand{\thesection}{Appendix \Alph{section}}
\renewcommand{\thesubsection}{\Alph{section}.\arabic{subsection}}
\counterwithin{equation}{section}
\renewcommand{\theequation}{\Alph{section}.\arabic{equation}}
\counterwithin{table}{section}
\renewcommand{\thetable}{\Alph{section}.\arabic{table}}

\section{Proofs of Predicted-Cost Alignment}
\label{app:incentive_alignment}

We use the fixed decision context and parameter conditions of
Section~\ref{subsec:bounded_alignment}. Within a lane calculation,
write $\bar z_n^{\,i}=(\rho_n,\bar v_n)$ and suppress the candidate
argument in $\Delta z_n^i=(\Delta\rho_n^i,\Delta\bar v_n^i)$.
Let $\mathcal A_i(m_i)$ contain the current and target lanes for a
lane change and be empty for keep. Only these lanes are perturbed.

\subsection{Bounded State Perturbations}
\label{app:state_perturbation}

Let $\bar N_n^i:=N_n^{\mathrm{in},y}+N_n^{\mathrm{out},y}$ be the
nonnegative reference lateral count, excluding ego's candidate
movement. Define
\begin{equation}
\psi_n^i:=\frac{\tau_i}{\tau_{\mathrm{rel}}}
\sup_{\rho\ge0}|V_n'(\rho)|
+\delta v_n^{\mathrm{free}}
\left(\frac{1}{\kappa}+\frac{\bar N_n^i}{L_n\kappa^2}\right).
\label{eq:app_psi_definition}
\end{equation}

\begin{lemma}[Bounded per-agent perturbation]
\label{lem:bounded_perturbation}
For Equations~\eqref{eq:delta_rho}--\eqref{eq:delta_v} and
nonnegative reference and candidate densities,
\begin{equation}
|\Delta\rho_n^i|\le\frac{1}{L_n},
\qquad
|\Delta\bar v_n^i|\le\frac{\psi_n^i}{L_n}<\infty.
\label{eq:app_perturbation_bound}
\end{equation}
\end{lemma}

\begin{proof}
Equation~\eqref{eq:delta_rho} gives the density bound. The mean
value theorem bounds the relaxation contribution to
$|\Delta\bar v_n^i|$ by
$(\tau_i/\tau_{\mathrm{rel}})\sup_{\rho\ge0}|V_n'(\rho)|/L_n$.
For the lateral-disturbance contribution, use the unsigned count
$\Delta N_n^i=L_n|\Delta\rho_n^i|\le1$ and the identity
\begin{equation}
\frac{\bar N_n^i+\Delta N_n^i}{\rho_n+\Delta\rho_n^i+\kappa}
-\frac{\bar N_n^i}{\rho_n+\kappa}
=\frac{\Delta N_n^i}{\rho_n+\Delta\rho_n^i+\kappa}
-\frac{\bar N_n^i\Delta\rho_n^i}
{(\rho_n+\Delta\rho_n^i+\kappa)(\rho_n+\kappa)}.
\label{eq:app_speed_drop_difference}
\end{equation}
Both denominators are at least $\kappa$. Multiplying by
$\delta\bar v_n(t_i)/L_n$, applying the triangle inequality, and
using $0\le\bar v_n(t_i)\le v_n^{\mathrm{free}}$ gives the second
term in $\psi_n^i/L_n$.
For the exponential fundamental diagram in
Equation~\eqref{eq:v_pred},
\begin{equation}
\sup_{\rho\ge0}|V_n'(\rho)|
=\frac{v_n^{\mathrm{free}}}{\rho_{\mathrm{cr}}}
(a-1)^{(a-1)/a}e^{-(a-1)/a}<\infty.
\label{eq:app_fd_derivative}
\end{equation}
Indeed, with $u=\rho/\rho_{\mathrm{cr}}$, maximizing
$u^{a-1}e^{-u^a/a}$ gives $u^a=a-1$. Thus $\psi_n^i$ is finite.
\end{proof}

\subsection{An Explicit Uniform Remainder Radius}
\label{app:remainder_bound}

For fixed lag, observed speeds, reference counts, and parameters,
consider the reference-state domain
\begin{equation}
\begin{split}
\mathcal D_i:=\bigl\{\mathbf z=((\rho_n,\bar v_n))_{n\in\mathcal L}:\;&
0\le\rho_n\le\rho_n^{\mathrm{jam}},\quad \bar v_n\in\mathbb R,\\
&0\le\rho_n+\Delta\rho_n^i(m_i)\le\rho_n^{\mathrm{jam}}
\quad\forall n,\ m_i\in\mathcal M_i\bigr\}.
\end{split}
\label{eq:admissible_reference_domain}
\end{equation}
Perturbations are evaluated from
Equations~\eqref{eq:delta_rho}--\eqref{eq:delta_v} at each reference.
The domain contains the reference used in the decision by assumption.
Define
\begin{equation}
\begin{split}
\bar r_i:=\max_{m_i\in\mathcal M_i}
\sum_{n\in\mathcal A_i(m_i)}\Bigg[
&\frac{(\zeta_1+\zeta_2)\tau_i\psi_n^i}
{v_n^{\mathrm{free}}L_n}
+\frac{\zeta_2\tau_i\rho_n^{\mathrm{jam}}(\psi_n^i)^2}
{8\eta(v_n^{\mathrm{free}})^2L_n}
+\frac{\zeta_3}{2q_n^{\max}}\Bigg].
\end{split}
\label{eq:explicit_remainder_bound}
\end{equation}
The sum is zero for keep. This is an explicit upper bound, with no
state-domain optimization or sampled maximum required.

\begin{lemma}[Uniform linearization bound]
\label{lem:remainder_bound}
For every reference in $\mathcal D_i$ and every feasible candidate,
$|\mathcal R_i(m_i;m_{\prec i})|\le\bar r_i<\infty$.
Consequently, $r_i^{\mathrm U}(\mathrm{keep})=0$ and
$r_i^{\mathrm U}(m_i)=\bar r_i$ for non-keep candidates satisfy
Equation~\eqref{eq:remainder_bound}.
\end{lemma}

\begin{proof}
For a lane-cost component $C$, write
\begin{equation}
\mathcal R_n^i[C]:=
C(\bar z_n^{\,i}+\Delta z_n^i)-C(\bar z_n^{\,i})
-\nabla C(\bar z_n^{\,i})^\top\Delta z_n^i.
\label{eq:app_component_remainder}
\end{equation}
The continuous instantaneous cost is affine plus bilinear, so
\begin{equation}
\mathcal R_n^i[C^{\mathrm{con}}]
=-\frac{\tau_iL_n}{v_n^{\mathrm{free}}}
\Delta\rho_n^i\Delta\bar v_n^i.
\label{eq:app_instantaneous_remainder}
\end{equation}
For the transitional cost, write
$C_n^{\mathrm{drop}}=\tau_iL_n\rho_n h_n^i(\bar v_n)$, where
\begin{equation}
\begin{split}
h_n^i(v)&:=\eta\log\!\left[1+\exp\!\left(
\frac{\bar v_n(t_i)-v}{\eta v_n^{\mathrm{free}}}\right)\right],\\
|(h_n^i)'(v)|&\le\frac{1}{v_n^{\mathrm{free}}},
\qquad
0\le(h_n^i)''(v)\le\frac{1}{4\eta(v_n^{\mathrm{free}})^2}.
\end{split}
\label{eq:app_softplus_derivative_bounds}
\end{equation}
Suppressing the indices on $h$, its remainder is
\begin{align*}
\mathcal R_n^i[C^{\mathrm{drop}}]=\tau_iL_n\Big\{
&\rho_n\bigl[h(\bar v_n+\Delta\bar v_n^i)-h(\bar v_n)
-h'(\bar v_n)\Delta\bar v_n^i\bigr]\\
&+\Delta\rho_n^i\bigl[h(\bar v_n+\Delta\bar v_n^i)-h(\bar v_n)\bigr]
\Big\}.
\end{align*}
Taylor's theorem and the derivative bounds give
\begin{equation}
|\mathcal R_n^i[C^{\mathrm{drop}}]|
\le\frac{\tau_iL_n}{v_n^{\mathrm{free}}}
|\Delta\rho_n^i\Delta\bar v_n^i|
+\frac{\tau_iL_n\rho_n}{8\eta(v_n^{\mathrm{free}})^2}
(\Delta\bar v_n^i)^2.
\label{eq:app_transitional_remainder_bound}
\end{equation}
The queue cost
$\varphi_n(\rho)=L_n^2[\rho-\rho_{\mathrm{cr}}]_+^2/(2q_n^{\max})$
is convex and continuously differentiable. Its derivative is
$L_n^2/q_n^{\max}$-Lipschitz, including across $\rho_{\mathrm{cr}}$.
Hence
\begin{equation}
0\le\mathcal R_n^i[C^{\mathrm{que}}]
\le\frac{L_n^2}{2q_n^{\max}}(\Delta\rho_n^i)^2.
\label{eq:app_queue_remainder_bound}
\end{equation}
Summing the weighted component bounds and applying
Lemma~\ref{lem:bounded_perturbation} and
$\rho_n\le\rho_n^{\mathrm{jam}}$ yields
Equation~\eqref{eq:explicit_remainder_bound}. All its terms are finite.
Keep has zero perturbation and remainder.
\end{proof}

The uniform bound uses the worst-case denominators $\kappa$ and
$\kappa^2$ and the global softplus curvature $1/(4\eta)$.
These choices ensure validity even at low density but can be
conservative for an individual decision. For fixed $\psi_n^i$ and
the other coefficients, the first two lane contributions in
Equation~\eqref{eq:explicit_remainder_bound} scale as $1/L_n$;
the queue contribution is at most $\zeta_3/(2q_n^{\max})$.
This is a conditional scaling statement: lag and reference counts
may themselves change with the sensing-region length.

\subsection{A Segment-Based Remainder Radius}
\label{app:segment_bound}

Fix a candidate and its keep reference. For each lane define
\begin{equation}
\mathcal S_n^i(m_i):=
\{\bar z_n^{\,i}+s\Delta z_n^i(m_i):0\le s\le1\}.
\label{eq:segment_domain}
\end{equation}
Here $s$ interpolates states, not physical time. Admissible endpoint
densities make every density on the segment nonnegative. No bound
on the finite endpoint speeds is needed for the derivative estimates
below. Set
\begin{equation}
\begin{split}
\rho_{n,\max}^{i,m_i}&:=\max\{\rho_n,\rho_n+\Delta\rho_n^i\},\\
v_{n,-}^{i,m_i}&:=\min\{\bar v_n,\bar v_n+\Delta\bar v_n^i\},\qquad
v_{n,+}^{i,m_i}:=\max\{\bar v_n,\bar v_n+\Delta\bar v_n^i\}.
\end{split}
\label{eq:segment_endpoints}
\end{equation}
With the observed speed held fixed, let
\[
x_n^i(v):=\frac{\bar v_n(t_i)-v}{\eta v_n^{\mathrm{free}}},
\qquad \sigma(x):=(1+e^{-x})^{-1}.
\]
The exact suprema of the two logistic factors on the speed interval are
\begin{align}
S_n^{i,m_i}&:=\sigma\bigl(x_n^i(v_{n,-}^{i,m_i})\bigr),
\label{eq:segment_slope_factor}\\
K_n^{i,m_i}&:=
\begin{cases}
\dfrac14,
&\bar v_n(t_i)\in[v_{n,-}^{i,m_i},v_{n,+}^{i,m_i}],\\[1mm]
\displaystyle\max_{v\in\{v_{n,-}^{i,m_i},v_{n,+}^{i,m_i}\}}
\sigma(x_n^i(v))[1-\sigma(x_n^i(v))],
&\text{otherwise}.
\end{cases}
\label{eq:segment_curvature_factor}
\end{align}
Define
\begin{align}
B_{n,\mathrm{con}}^i(m_i)
&:=\zeta_1\frac{\tau_iL_n}{v_n^{\mathrm{free}}}
|\Delta\rho_n^i\Delta\bar v_n^i|,
\label{eq:segment_con_radius}\\
B_{n,\mathrm{drop}}^i(m_i)
&:=\zeta_2\tau_iL_n\left[
\frac{S_n^{i,m_i}}{v_n^{\mathrm{free}}}
|\Delta\rho_n^i\Delta\bar v_n^i|
+\frac{\rho_{n,\max}^{i,m_i}K_n^{i,m_i}}
{2\eta(v_n^{\mathrm{free}})^2}(\Delta\bar v_n^i)^2
\right],
\label{eq:segment_drop_radius}\\
B_{n,\mathrm{que}}^i(m_i)
&:=\zeta_3\frac{L_n^2}{2q_n^{\max}}
(\Delta\rho_n^i)^2
\mathbf 1\{\rho_{n,\max}^{i,m_i}>\rho_{\mathrm{cr}}\},
\label{eq:segment_queue_radius}\\
r_i^{\mathrm{seg}}(m_i)
&:=\sum_{n\in\mathcal L}\left[
B_{n,\mathrm{con}}^i(m_i)+B_{n,\mathrm{drop}}^i(m_i)
+B_{n,\mathrm{que}}^i(m_i)\right].
\label{eq:segment_remainder_radius}
\end{align}

\begin{lemma}[Segment remainder bound]
\label{lem:segment_remainder}
For the fixed reference and candidate endpoints,
\[
|\mathcal R_i(m_i;m_{\prec i})|\le r_i^{\mathrm{seg}}(m_i),
\qquad r_i^{\mathrm{seg}}(\mathrm{keep})=0.
\]
For perturbations satisfying Lemma~\ref{lem:bounded_perturbation}
and endpoint densities in $[0,\rho_n^{\mathrm{jam}}]$,
$r_i^{\mathrm{seg}}(m_i)\le\bar r_i$.
\end{lemma}

\begin{proof}
Equation~\eqref{eq:app_instantaneous_remainder} gives the exact
instantaneous-cost remainder. Its weighted absolute value equals
$B_{n,\mathrm{con}}^i(m_i)$.
For the transitional cost, the nonzero Hessian entries are
\[
\frac{\partial^2 C_n^{\mathrm{drop}}}{\partial\rho\,\partial v}
=-\frac{\tau_iL_n}{v_n^{\mathrm{free}}}\sigma(x_n^i(v)),
\qquad
\frac{\partial^2 C_n^{\mathrm{drop}}}{\partial v^2}
=\frac{\tau_iL_n\rho}{\eta(v_n^{\mathrm{free}})^2}
\sigma(x_n^i(v))[1-\sigma(x_n^i(v))].
\]
Since $x_n^i(v)$ decreases in $v$, the maximum slope factor occurs
at $v_{n,-}^{i,m_i}$. The logistic curvature is largest at
$x_n^i(v)=0$, or at the nearest interval endpoint when zero is not
attained. This proves the formulas for $S_n^{i,m_i}$ and
$K_n^{i,m_i}$ without sampling the segment.

The integral remainder formula gives
\begin{equation}
\mathcal R_n^i[C^{\mathrm{drop}}]
=\int_0^1(1-s)(\Delta z_n^i)^\top
\nabla^2C_n^{\mathrm{drop}}(\bar z_n^{\,i}+s\Delta z_n^i)
\Delta z_n^i\,\mathrm ds.
\label{eq:segment_integral_remainder}
\end{equation}
Bound the density by $\rho_{n,\max}^{i,m_i}$ and the logistic
factors by $S_n^{i,m_i}$ and $K_n^{i,m_i}$. The two mixed Hessian
terms and $\int_0^1(1-s)\,\mathrm ds=1/2$ give the mixed
coefficient one and the speed-curvature coefficient one half in
$B_{n,\mathrm{drop}}^i(m_i)$.
If $\rho_{n,\max}^{i,m_i}\le\rho_{\mathrm{cr}}$, the queue cost
and its remainder vanish on the segment. Otherwise,
Equation~\eqref{eq:app_queue_remainder_bound} applies, including
segments crossing $\rho_{\mathrm{cr}}$.
Summing the three weighted bounds proves the remainder inequality.
Keep has zero perturbation, so all three radii vanish.
Finally, $S_n^{i,m_i}\le1$, $K_n^{i,m_i}\le1/4$,
$\rho_{n,\max}^{i,m_i}\le\rho_n^{\mathrm{jam}}$, and
Lemma~\ref{lem:bounded_perturbation} bound each lane contribution
by its counterpart in Equation~\eqref{eq:explicit_remainder_bound}.
\end{proof}

These bounds differentiate the cost with respect to its state
arguments, not through the prediction algorithm. If a numerical
projection is applied to predictions, the reference, candidate
perturbation, and score must all use the same projected endpoints
for the segment guarantee to apply. A radius computed from projected
endpoints does not certify a score formed from a different,
unprojected perturbation. The explicit uniform bound additionally
requires the perturbation bounds in
Lemma~\ref{lem:bounded_perturbation}.

\subsection{Action Comparisons and Selection Guarantees}
\label{app:pairwise_alignment}

\begin{proof}[Proof of Theorem~\ref{thm:bounded_pairwise_alignment}]
Suppress the fixed history. Subtracting the two remainder identities gives
\begin{equation}
\mathcal C_i(m_i')-\mathcal C_i(m_i'')
=J_i(m_i')-J_i(m_i'')+\mathcal R_i(m_i')-\mathcal R_i(m_i'').
\label{eq:app_pairwise_identity}
\end{equation}
The triangle inequality and Equation~\eqref{eq:remainder_bound}
give Equation~\eqref{eq:pairwise_alignment}.
For any competitor $m_i\ne m_i^\star$,
\[
\mathcal C_i(m_i^\star)-\mathcal C_i(m_i)
\le J_i(m_i^\star)-J_i(m_i)+r_i(m_i^\star)+r_i(m_i).
\]
The comparison with $m_i=m_i^\star$ is exactly zero. Taking the
maximum over all candidates gives the bound by $\mathcal B_i$.
Since $J_i(m_i^\star)\le J_i(m_i)$, each competitor's expression
is at most $r_i(m_i^\star)+\max_{m_i}r_i(m_i)$, proving
Equation~\eqref{eq:local_system_regret}, also when the candidate
set is a singleton.

If keep is feasible, score minimization gives
$J_i(m_i^\star)\le J_i(\mathrm{keep})=0$.
Using its zero remainder in
Equation~\eqref{eq:local_taylor_identity} proves
Equation~\eqref{eq:bounded_keep_degradation}.
Finally, Equation~\eqref{eq:app_pairwise_identity} implies
\[
\mathcal C_i(m_i')-\mathcal C_i(m_i'')
\le J_i(m_i')-J_i(m_i'')+r_i(m_i')+r_i(m_i''),
\]
which proves Equation~\eqref{eq:certified_system_descent}.
Setting the second candidate to keep yields
Equation~\eqref{eq:segment_keep_certificate} with the segment radius.
The latter comparison remains valid against the defined keep
reference even if keep is infeasible; in that case,
$J_i(m_i^\star)\le0$ is not automatic.
\end{proof}


\subsection{Proof of Single-Pass Sequential Coordination}
\label{app:one_pass_pne}

\begin{proof}[Proof of Proposition~\ref{prop:one_pass_pne}]
For the first CAV, the assigned cost is evaluated over
a finite nonempty candidate set, so a minimizing lane choice
exists. After the first $i-1$ CAVs have committed their
lane choices, the predecessor commitments $m_{\prec i}^\star$
are available for constructing CAV $i$'s assigned cost.
Its finite nonempty candidate set likewise admits a
minimizer. Induction therefore establishes that the
recursion selects a lane choice for every CAV.

By Equation~\eqref{eq:predecessor_only}, subsequent
commitments do not modify the assigned cost used in
CAV $i$'s comparison. Its selected lane choice consequently
remains a minimizer of that assigned cost, and no earlier
lane-choice problem needs to be solved again.
Evaluating each candidate once requires at most
$\sum_{i=1}^{N^{\mathrm{CAV}}}|\mathcal M_i|$
cost evaluations. Since $|\mathcal M_i|\leq 3$,
this number is at most $3N^{\mathrm{CAV}}$.
\end{proof}

\section{MAPPO Executor Training}
\label{app:mappo_training}

\begin{table}[H]
\centering
\caption{MAPPO network and training parameters.}
\label{tab:mappo_training}
\small
\renewcommand{\arraystretch}{1.1}
\begin{tabular}{ll}
\toprule
\textbf{Parameter} & \textbf{Setting} \\
\midrule
Actor inputs & 12 local features \\
Critic inputs & 12 local and 10 global features \\
Hidden layers (actor and critic) & $128 \times 128$, tanh \\
Actor output distribution & Beta \\
Discount factor $\gamma$ & 0.99 \\
GAE parameter $\lambda$ & 0.95 \\
PPO clipping parameter & 0.2 \\
Entropy coefficient & 0.001 \\
Value-loss coefficient & 0.5 \\
Initial learning rate & $3\times10^{-4}$ \\
Epochs per update & 6 \\
Minibatch size & 1,024 \\
Training seeds & 3 \\
Budget per seed & $2\times10^6$ agent samples \\
\bottomrule
\end{tabular}
\end{table}

The shared MAPPO executor was trained on a weaving section with 50\% CAV penetration using three 180 s demand profiles
covering steady demand, a demand transition, and an on-ramp surge. The executor outputs an IDM acceleration residual. Its network and optimization settings are summarized in Table~\ref{tab:mappo_training}.

The reward combines team and local terms as
$r=0.2r_{\mathrm{team}}+0.8r_{\mathrm{local}}$.
The team term accounts for speed, congestion, and collisions.
The local term accounts for speed, gap shortfall, TTC,
acceleration, IDM tracking, target-lane deviation,
harsh braking, and jerk.
Arrival and failed-exit terminal rewards are $+1$ and $-1$,
respectively, and the training harsh-braking threshold is
$-2.5$~m/s$^2$.

A single checkpoint was selected from 68 candidates by mean
agent return under deterministic execution across 21 validation
conditions spanning three demand profiles and seven policies.
The selected checkpoint had accumulated 1,006,749 agent samples.
Validation and testing used separate random seeds within the same
geometry and overlapping demand ranges.
All evaluated lane-choice methods shared this frozen executor
under the one-shot evaluation protocol.

\end{document}